\pdfoutput=1
\documentclass[pdflatex,sn-nature]{sn-jnl} 

\usepackage{graphicx}
\usepackage{amsmath,amssymb,amsfonts}
\usepackage{booktabs}
\usepackage{url}
\usepackage{xcolor}
\usepackage{algorithmicx}
\usepackage{algorithm,algpseudocode}

\begin{document}

%%%%%%%%%%%%%%%% TITLE %%%%%%%%%%%%%%%%
\title[Robust Phase Retrieval]{Robust Phase Retrieval via Programmable Unitary Projections}

%%%%%%%%%%%%%%%% AUTHORS AND AFFILIATIONS %%%%%%%%%%%%%%%%
% Note: The Nature template uses sequential \author and \affil commands. 
% Corresponding authors are denoted with an asterisk (*) and require an email.

\author*[1]{\fnm{Kevin} \sur{Zelaya}}\email{kzmeme@rit.edu}
\equalcont{These authors contributed equally to this work.}

\author[2]{\fnm{Rasool} \sur{Keshavarz}}
\equalcont{These authors contributed equally to this work.}

\author[2]{\fnm{Negin} \sur{Shariati}}

\author*[1]{\fnm{Mohammad-Ali} \sur{Miri}}\email{ali.miri@rit.edu}

\affil[1]{\orgdiv{Department of Electrical and Microelectronic Engineering}, \orgname{Rochester Institute of Technology}, \orgaddress{\city{Rochester}, \state{New York}, \postcode{14623}, \country{USA}}}

\affil[2]{\orgdiv{RF and Communication Technologies Research Laboratory}, \orgname{University of Technology Sydney}, \orgaddress{\city{Sydney}, \country{Australia}}}

%%%%%%%%%%%%%%%% ABSTRACT %%%%%%%%%%%%%%%%
\abstract{Phase retrieval recovers the phase of a complex signal from intensity-only measurements. Conventional hardware requires interference with a reference source to reveal phase information. Alternative computational approaches often use non-convex optimization and lack guaranteed global convergence. The PhaseLift method addresses these challenges by lifting and reformulating the problem as a semidefinite program, enabling phase recovery from random intensity projections. Although PhaseLift has rigorous theoretical foundations, it is impractical in many applications because it requires several known projections of the information vector, which is not feasible at the physical layer. In this work, we present a programmable microwave hardware front-end for PhaseLift-compatible phase retrieval, combining analog unitary projections at the physical layer with digital semidefinite programming in post-processing. To this end, we use programmable microwave unitary circuits to perform the required structured pseudo-random projections of the information vector onto intensities for the PhaseLift algorithm. For the ten-port inputs tested experimentally, the reconstructions typically stabilized after approximately six programmed projections. Our results show a practical, local-oscillator-free path to phase retrieval in analog hardware, suggesting promising use in on-chip phase measurement and vector demodulation for microwave sensing, signal processing, and radar systems.}

\maketitle
%%%%%%%%%%%%%%%% START OF MAIN TEXT %%%%%%%%%%%%%%%

\section*{Introduction}
Phase retrieval remains a cornerstone inverse problem in wave physics, central to recovering the phase information of electromagnetic fields from intensity-only measurements. This necessity arises because conventional detectors, ranging from optical CCDs to microwave power sensors, are inherently insensitive to phase and record only the time-averaged energy flux. Despite this loss of phase information, the phase still carries critical information about the topography, refractive index, and structural complexity of the scatterer. Historically, phase retrieval was introduced in X-ray crystallography to reconstruct molecular structures from scattered intensities~\cite{sayre1952some,millane1990phase}, often relying on iterative algorithms applied to far-field Fourier transform data~\cite{fienup1978reconstruction,cederquist1988phase}. In free-space optical systems, phase retrieval is accomplished by coherently interfering an unknown wave with a well-characterized reference beam. The target wave and the reference beam are combined prior to detection, revealing the phase content by measuring only the corresponding power~\cite{goodman1996introduction}. Compact integrated optical systems further exploit this approach, in which the reference arm is typically referred to as the local oscillator (LO), and wave interference is implemented via lensless systems \cite{xu2022phase}.

Ptychography is another prime example of the lensless method used for optical imaging of complex targets~\cite{wang2025ptychography}. This technique relies on projecting scattered waves through diffractive elements; as more diffractive components are introduced, more redundant information becomes available for intensity and phase reconstruction. Advanced nanoscale fabrication techniques have enabled finer diffractive layers, allowing the creation of subwavelength metasurfaces capable of sophisticated wavefront manipulation~\cite{zhang2016phase,mengu2022classification,liu2024metalenses,cheng2025tunable}. Although these metasurfaces provide precise control over scattered phases, they also generate complex diffraction patterns that challenge traditional analytical solvers. To address this, deep learning frameworks have emerged as a powerful alternative, leveraging neural networks to perform high-fidelity phase reconstruction from diffraction data~\cite{wang2020phase,lee2026neural,rivenson2018phase,peng2020neural}. For comprehensive reviews of the field, see Refs.~\cite {shechtman2015phase,dong2023phase}. 

In terms of algorithmic approaches, phase retrieval has progressed from simple iterative methods to robust convex-optimization-based frameworks. In the former, the Gerchberg-Saxton (GS) algorithm~\cite{gerchberg1994practical,huang2020generalizing}, along with the error-reduction and hybrid input-output (HIO) algorithms~\cite{fienup1982phase}, are among the most well-known iterative projection algorithms. These methods alternate between the spatial and Fourier domains, applying known constraints, such as measured intensity in the Fourier domain and object support in the spatial domain, at each step until convergence is achieved. Alternatively, methods based on random measurements, also known as sensing approaches, have shown success in reconstructing signals both in amplitude and phase, provided that enough random measurements are performed~\cite{bahmani2017phase,yonel2022spectral,choudhury2024robust1,choudhury2024robust2}. In this regard, \textit{Wirtinger Flow}~\cite{candes2015phase} has emerged as a computationally efficient nonconvex optimization framework. Despite its non-convexity, exact signal recovery can be achieved with high probability if sufficient dispersion patterns (sensing vectors) are available during measurement. Further generalizations~\cite{yonel2019generalization} ensure the existence of a local basin where the objective function becomes strongly convex if enough sensing vectors are provided. Recently, physics-inspired techniques based on XY-Hamiltonians have successfully reconstructed phases from coded-diffraction patterns (CDPs) in a photonic network~\cite{wang2026phase}.

Within the framework of convex optimization, PhaseLift~\cite{candes2013phaselift} provides a robust solution by leveraging semidefinite programming to reformulate phase retrieval as a rank-one matrix recovery problem. This convexification enables optimization tools that guarantee exact recovery under specific sampling conditions, bypassing the local-minima stagnation common to traditional iterative solvers. Although initial PhaseLift recovery guarantees assumed independent Gaussian sensing vectors~\cite{candes2013phaselift}, subsequent works have established that structured unitary modulations, specifically CDPs~\cite{candes2015cdp} and spherical or unitary $t$-designs~\cite{gross2015partial,kueng2017low}, derandomize PhaseLift while preserving near-optimal $\mathcal{O}(N \operatorname{polylog} N)$ sample complexity. The efficacy of such convex relaxation schemes extends to other domains, including velocity recovery in synthetic aperture radar imaging~\cite{thammakhoune2021phase} and high-resolution microscopy computational imaging (ptychography)~\cite{yeh2015experimental,horstmeyer2015solving}. Despite its conceptual elegance and strong theoretical guarantees, PhaseLift is better viewed as a mathematical framework than a practically deployable measurement strategy in many physical settings. In particular, its recovery guarantees typically rely on ensembles of carefully designed or effectively random sensing projections that are difficult to realize faithfully in hardware%\added{, especially at microwave and RF wavelengths where free-space diffractive setups suffer from prohibitive aperture sizes}
. As a result, although PhaseLift provides fundamental insight into the structure of phase retrieval, its direct implementation is often limited by the lack of physically accessible projection operators.

In this work, we present a programmable microwave hardware front-end for PhaseLift-compatible phase retrieval, pairing an analog unitary projection circuit at the physical layer with convex semidefinite programming in digital post-processing. To achieve this, we developed a low-depth, integrated microwave device capable of executing structured unitary projections to realize pseudo-random projections in hardware. The proposed signal-reconstruction scheme, as illustrated in Fig.~\ref{fig:PL_scheme}, employs a unitary, two-layer hardware architecture comprising tunable phase-shifter arrays and fixed-power dividers. This programmability enables on-demand generation of the necessary unitary projections for accurate and robust phase retrieval via the convex PhaseLift algorithm. Crucially, the unitary design provides an inherently power-conserving solution, avoiding the power sampling required for interference in traditional LO-based approaches. Furthermore, the device generates $N$ sensing vectors that are approximately mutually orthogonal for each phase setting, reducing the number of consecutive physical measurements required and supporting both convex PhaseLift and non-convex Wirtinger Flow reconstruction in post-processing. We experimentally demonstrate the recovery of dense and sparse ten-dimensional noisy complex-valued vectors. Finally, the convex optimization process driven by our hardware measurements is fully compatible with conventional semidefinite programming solvers, such as interior-point and operator-splitting methods~\cite{nemirovski2008interior,roos2005interior,odonoghue2016conic}, ensuring robust convergence even in the presence of noise.

% --------------------------------------------------------------------------
\section*{Results}
\subsection*{Unitary mixing for lossless phase retrieval}
\label{sec:unitary}
Most phase-retrieval methods require a Local Oscillator (LO) to generate interference patterns that can reveal the phase of the Device Under Test (DUT). This presents challenges for autonomous and integrated devices, as an external signal must be produced within the device. Otherwise, an external oscillator must be connected, which undermines the concept of an autonomous device. To address this issue, a LO-free method must be established to determine the phase solely from DUT power measurements. 

Without loss of generality, let us consider the signal under consideration as an $N$-dimensional normalized complex-valued vector $\mathbb{C}^{N}\ni\mathbf{x}:=(x_{1},\ldots,x_{N})$, with $\Vert \mathbf{x}\Vert^{2}=1$. Indeed, this cannot be achieved in a single-shot power measurement, as we only collect $N$ out of the $2N-1$ parameters characterizing the signal $\mathbf{x}$, where we have factored out an arbitrary global phase. In conventional phase retrieval mechanisms, the signal is interfered with a LO so that the resulting signal reveals the phase of $\mathbf{x}$ with respect to the LO. This poses a significant challenge if $N$ is large, as all the components of the signal must be interfered with the LO to extract their relative phases. 

\begin{figure}[t!]
    \centering
    \includegraphics[width=0.95\linewidth]{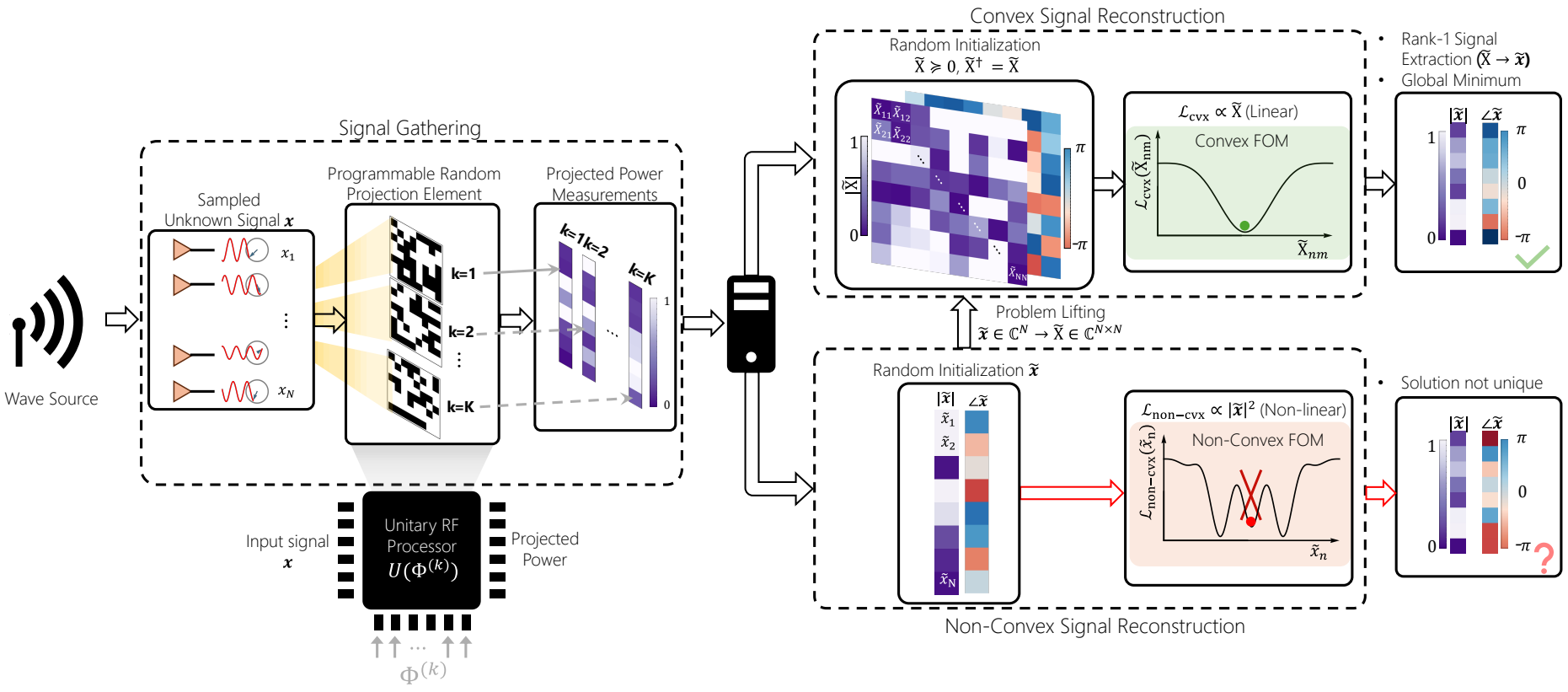}
    \caption{\textbf{Signal reconstruction scheme.} A wave signal is sampled into an $N$-port receiver, rendering an unknown $N$-dimensional complex-valued signal $\mathbf{x}$. In the analog microwave device, the signal is passed through a single programmable unitary processor $U(\Phi^{(k)})$, controlled by external parameters $\Phi^{(k)}$, which randomly projects the information in $\mathbf{x}$, so that its phase content can be accessed via power measurements. In the digital post-processing back-end, signal recovery is achieved by \textit{lifting} the problem from a vector optimization ($\tilde{\mathbf{x}}\in\mathbb{C}^{N}$) to a matrix optimization ($\tilde{X}\in\mathbb{C}^{N\times N}$). The optimization on $\tilde{\mathbf{x}}$ typically yields a non-convex Figure of Merit (FOM). Instead, the lifted problem and random sampling guide the optimization toward a convex FOM. 
    }
    \label{fig:PL_scheme}
\end{figure}

The signal-reconstruction scheme illustrated in Fig.~\ref{fig:PL_scheme} requires a sequence of random projectors to mix the incoming signal $\mathbf{x}$, producing measurable interference patterns at the power detectors. We implement these projectors using a single programmable hardware component, henceforth referred to as the \textit{mixer}, which has been pre-characterized across $K$ distinct settings. Each setting $k \in \{1, \dots, K\}$ generates a specific \textit{sensing element}. Mathematically, the mixer is represented by the unitary transfer matrix $U(\Phi^{(k)}) \in U(N)$, where $\Phi^{(k)}$ denotes the $k$-th parameter set used to configure the device.

It is convenient to express the transmission matrices associated with the mixer in terms of their columns and rows via $U^{(k)}:=U(\Phi^{(k)})\equiv (\mathbf{u}_{1}^{(k)}, \ldots, \mathbf{u}_{N}^{(k)})^{T},$ with $\mathbf{u}^{(k)}_{n}\in\mathbb{C}^{N}$ a complex-valued $N$-dimensional column vector. From the latter, we generate the set of output vectors $\{\mathbf{y}^{(k)}\}_{k=1}^{K}$ and intensity measurements $\{ \overline{\mathbf{y}}^{(k)} \}_{k=1}^{K}$, given by the linear operation
\begin{equation}
\mathbf{y}^{(k)} := U(\Phi^{(k)})\mathbf{x}\equiv(y^{(k)}_{1},\ldots, y^{(k)}_{N})^{T}, \qquad \overline{\mathbf{y}}^{(k)} := ( \vert y^{(k)}_{1} \vert^{2}, \ldots, \vert y^{(k)}_{N} \vert^{2} )^{T} ,
\end{equation}
where $y_{n}^{(k)}=\left[ \mathbf{u}^{(k)}_{n} \right]^{T}\mathbf{x}$. 

\begin{figure}[t!]
    \centering
    \includegraphics[width=0.95\linewidth]{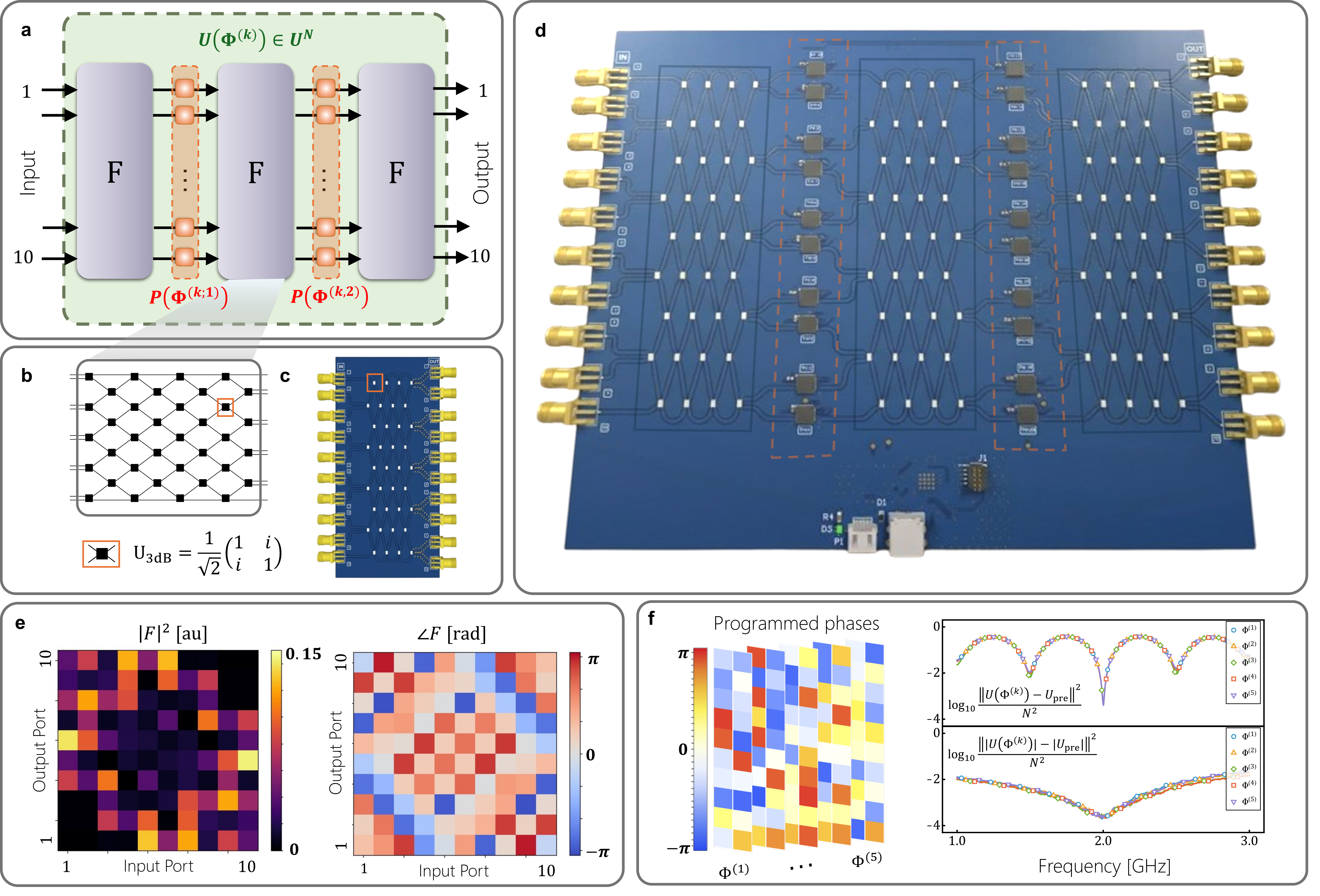}
    \caption{
    \textbf{Programmable and unitary microwave mixer design.} 
    \textbf{a} 
    Block diagram of the proposed microwave unitary mixer used in the signal reconstruction scheme. The passive layers $F$ interlace with two programmable phase layers. 
    \textbf{b} 
    Passive layer $F$ design for microwave applications using a network of two-port 3 dB power dividers. The transmission matrix of each two-port power divider is shown for completeness. \textbf{c} Printed Circuit Board (PCB) layout for a standalone power divider network ($F$) used for benchmarking purposes. 
    \textbf{d} 
    Complete fabricated unit incorporating SMA RF connectors for coupling in and out. Three layers of power divider networks (black rectangle) and two layers of programmable 6-bit digital phase shifters (orange dashed) represent the low-depth interlaced architecture used for subsequent signal mixing.
    \textbf{e} 
    Experimental characterization of the transmission matrix for the standalone power-divider network $F$ in panel~\textbf{c}. 
    \textbf{f} 
    Sampling phase sets $\{\Phi^{(k)}\}_{k=1}^{K}$ (left panel) used to program the microwave unitary mixer. The phases were randomly sampled and approximated to the closest phase allowed by the 6-bit IC. The frequency response of the error (right panel) between the corresponding predicted and measured transmission matrices is presented.
    }
    \label{fig:F1}
\end{figure}

In the context of phase-retrieval algorithms, the column vectors $\mathbf{u}^{(k)}_{n}$ of the transmission matrices $U^{(k)}$ play the role of the sensing vectors, which, together with the intensity measurements vectors $\overline{\mathbf{y}}^{(k)}$, are the known quantities in the experimental setup. We use a unitary mixer based on the low-depth variant of the microwave interleaved architecture introduced in Ref.~\cite{keshavarz2025programmable}, and illustrated in Fig.~\ref{fig:F1}\textbf{a}. The device design comprises $M=2$ layers of active phase components, $P(\Phi^{(m)})$, interleaved by three passive layers $F$. See Materials and Methods sections for details. 

Thus, by programming the phases, the transfer matrix of the unitary mixer updates. The selection of the passive layer $F$ is typically done so that it mixes its input components, achieved if $F$ fulfills the proper density criterion, as is the case when $F$ renders the discrete fractional Fourier transform~\cite{markowitz2023auto} and discrete Fourier transform~\cite {Pastor21}, among others~\cite{zelaya2024goldilocks}. This class of architectures has been shown to universally represent any unitary matrix if $M=N+1$ layers are used~\cite{markowitz2023auto,alvarez2025universality,keshavarz2025programmable}. However, scaling a full-depth $M=N+1$ universal architecture to an $N=10$ port microwave system would require $M=11$ active layers ($110$ phase shifters and $12$ passive coupler stages), incurring prohibitive insertion loss. For the current signal reconstruction scheme, universality of the unitary mixer $U(\Phi)$ is not necessary; instead, structured pseudo-randomness in the columns of the transfer matrices suffices, as discussed in the algorithm below~\cite{candes2015cdp,gross2015partial,kueng2017low}. In fact, Ref.~\cite{zelaya2025integrated} showed that non-universal low-depth networks can create signals with complex white-noise statistics for this task, which ultimately reduces both the number of layers and the device footprint.

Here, we introduce a 10-port realization in the microwave domain by implementing the passive layer $F$ using a network of two-port couplers with 3 dB splitting ratios. The topology of such a layer and the transfer matrix of each 3 dB coupler, provided by the manufacturer~\cite{IC_3db}, are shown in Fig.~\ref{fig:F1}\textbf{b}. For prototyping and benchmarking, Fig.~\ref{fig:F1}\textbf{c} shows the circuit layout of a single passive layer $F$. As discussed later, this standalone $F$ layer can be utilized as a 10-dimensional state generator, with its output fed into the device and the reconstruction scheme. 

Fig.~\ref{fig:F1}\textbf{d} depicts the fully fabricated 10-port signal reconstruction unit, which employs high-precision SMA RF connectors to ensure robust input and output coupling with minimal insertion loss. The device features three layers of power-divider networks (black solid lines), forming a low-depth interlaced architecture. The active layer is implemented using programmable 6-bit digital phase shifters with integrated CMOS drivers~\cite{IC_6bit_PS} (orange-dashed lines), a low-power solution that provides precise control over signal phase. The 6-bit resolution allows for $2^6$ discrete phase states, enabling the high-fidelity manipulation required for subsequent complex signal mixing and matrix operations.

The hardware reliability is benchmarked in two stages. First, the transmission matrix of the standalone power-divider network is fully characterized in both intensity and phase. The results are shown in Fig.~\ref{fig:F1}\textbf{e} at the operational frequency of 2.0 GHz. Next, the programmable device is estimated by using the theoretical model in Eq.~\eqref{eq:u_mixer} with $F$ from the previous characterization and by sampling random phase sets $\Phi^{(k)}$, redefining the predicted transmission $U_{\textnormal{pre}}$. In the experiment, the closest $6$-bit approximations of the phases are loaded into the device, and the corresponding transmission $U(\Phi)$ is characterized. Both the predicted and measured transmissions are compared through the Frobenius error norm at different wavelengths. These results are summarized in Fig.~\ref{fig:F1}\textbf{f}, which shows good agreement between the predicted and measured transmission matrices when the device is operated at the target 2.0 GHz frequency.

% --------------------------------------------------------------------------
\subsection*{PhaseLift convex optimization and its microwave implementation}
\label{sec:phaselift}
PhaseLift is a mathematical approach and algorithm for solving phase-retrieval problems~\cite{candes2013phaselift}, transforming a complex non-convex optimization problem into a tractable convex one. In a general phase retrieval problem, we aim to recover the signal $\mathbf{x} \in \mathbb{C}^{N}$ from power measurements, which we can conveniently write as
\begin{equation}
    \overline{y}_n^{(k)} =  \vert\langle \mathbf{u}_{n}^{(k)}, \mathbf{x} \rangle\vert^2, \quad n \in\{ 1, \dots, N\} , \, k\in\{1,\ldots,K\} ,
\label{eq:y1}
\end{equation}
where $\langle \mathbf{z}_{1},\mathbf{z_{2}}\rangle:\mathbb{C}^{N}\times\mathbb{C}^{N}\rightarrow\mathbb{C}$ stands for the Hermitian inner product in $\mathbb{C}^{N}$.

\begin{figure}[!ht]
    \centering
    \includegraphics[width=0.8\linewidth]{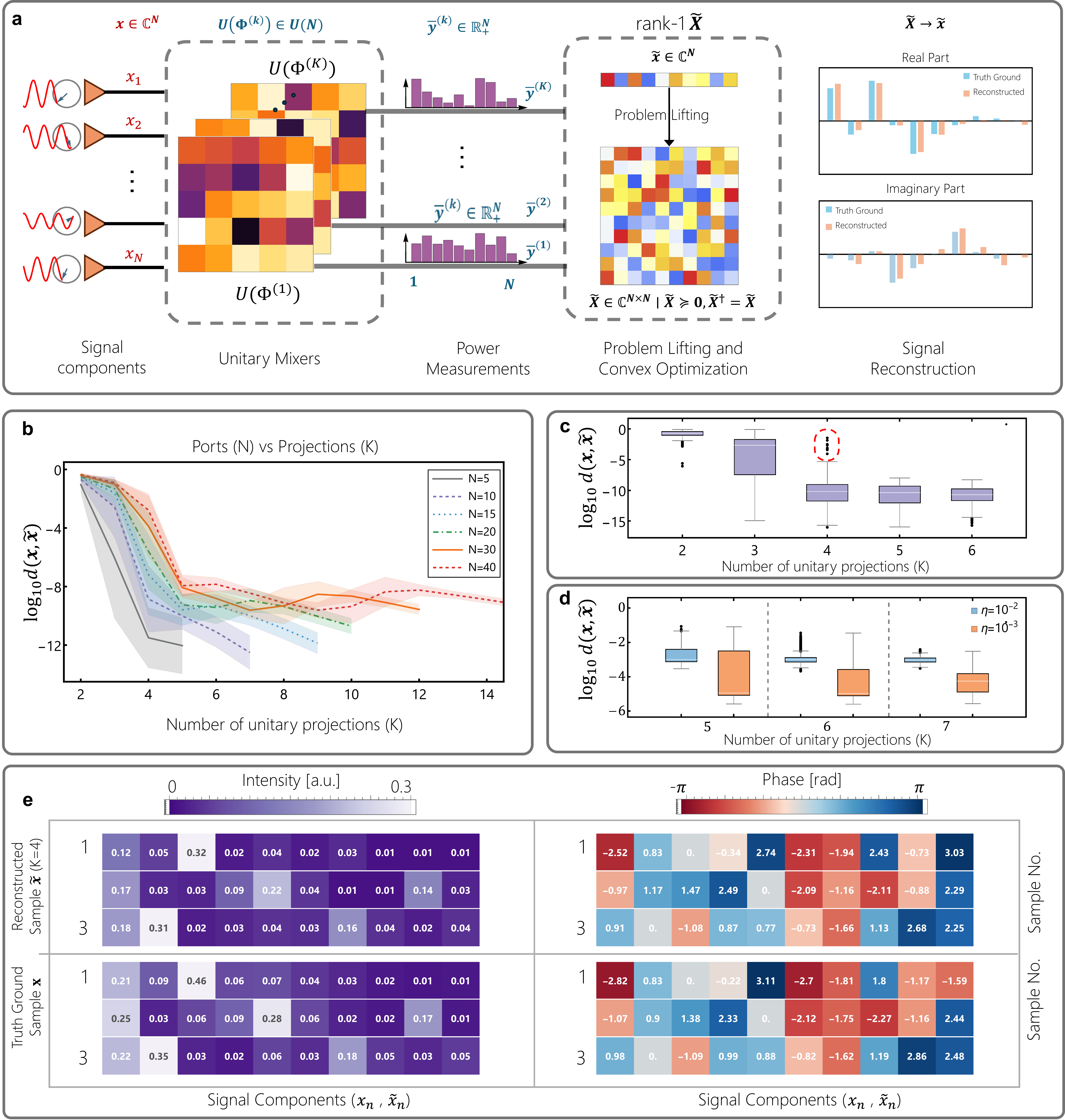}
    \caption{\textbf{Numerical performance and reconstruction bounds.} 
    \textbf{a} 
    Schematic of the reconstruction process. An unknown signal $\mathbf{x}$ is modulated by a programmable mixer $U(\Phi^{(k)})$ with a pre-characterized response for phase settings $\Phi^{(k)}$. Post-processing uses Phaselift and convex optimization to retrieve the signal estimate $\tilde{\mathbf{x}}$. Red and green text denote known and unknown quantities, respectively. 
    \textbf{b}  
    Numerical scaling of the PhaseLift protocol using an ideal mixer $U(\Phi^{(k)})$ across varying signal dimensions $N$. Each data point represents 1,000 random samples for each combination of $N$ and projection count $K$.
    \textbf{c} 
    Reconstruction error for $N=10$ using the mixer proposed in Fig.~\ref{fig:F1}, performed over 1,000 random targets for varying $K$. Individual dots indicate statistical outliers.
    \textbf{d} 
    Robustness analysis showing reconstruction error for 1,000 noisy samples $\mathbf{x} + \eta \mathbf{r}$, where $\eta$ scales the perturbation and $\mathbf{r} \sim \mathcal{N}(0, 1)$ represents complex-valued Gaussian noise. 
    \textbf{e}  Representative reconstruction examples for $K=4$, illustrating the three highest-error outliers marked in the red-dashed circle in \textbf{c}.
    }
    \label{fig:F2}
\end{figure}

In a lossless $N$-port unitary network ($U^{(k)} \in U(N)$), each row vector $\mathbf{u}_{n}^{(k)}$ lies on the complex unit sphere $\mathbb{S}^{N-1}$ ($\|\mathbf{u}_{n}^{(k)}\|_{2} = 1$) while the $N$ rows acquired simultaneously in configuration $k$ form a mutually orthogonal basis ($\langle \mathbf{u}_{n}^{(k)}, \mathbf{u}_{m}^{(k)} \rangle = \delta_{nm}$)~\cite{gross2015partial,zelaya2025integrated}. Because the unitary mixer $U(\Phi)$ is programmable, we can create as many sensing vectors as needed. Indeed, we generate a set of $K$ unitary projections, each created from the set of phases $\Phi^{(k)}$. This effectively generates $NK$ power measurements from which the signal reconstruction shall be implemented, as illustrated in the schematic workflow in Fig.~\ref{fig:F2}\textbf{a}.

% ---------------
% ---------------

This system is quadratic in $\mathbf{x}$, making it non-convex and NP-hard to solve directly because of the many local minima. The novelty of PhaseLift lies in an algebraic transformation that \textit{lifts} the problem into a higher dimension to achieve linearity. To this end, it is worth noting that the quadratic expression $\vert\langle \mathbf{u}_{n}^{(k)}, \mathbf{x} \rangle\vert^2$ can be rewritten using the matrix trace. If we define a rank-1 matrix $X = \mathbf{x}\mathbf{x}^{\dagger}$, then the intensity measurement can be rewritten as 
$
    \overline{y}_{n}^{(k)} \equiv \operatorname{Tr} \left( \mathbf{u}_{n}^{(k)} \left[ \mathbf{u}_{n}^{(k)} \right]^{\dagger} \mathbf{x} \mathbf{x}^{\dagger} \right) = \operatorname{Tr}(A_n^{(k)} X) ,
$
where $A_n^{(k)} = \mathbf{u}_{n}^{(k)} \left[ \mathbf{u}_{n}^{(k)} \right]^{\dagger}$ are known measurement matrix related to the sensing vectors $\mathbf{u}_{n}^{(k)}$, which are in turn known \textit{a priori}.

In this form, the initially square intensity-fitting problem, $\mathbf{x}^{\dagger}\mathbf{x}$, reduces to a linear fit for the matrix $X$. Thus, the problem reduces to finding a matrix $X$ such that $\operatorname{Tr}(A_{n}^{(k)} X) = \overline{y}_{n}^{(k)}$, subject to $X$ being positive semidefinite ($X \succeq 0$) and a minimal rank one. Indeed, the rank-1 constraint is non-convex and NP-hard, but Cand\`es \textit{et al.}~\cite{candes2013phaselift} showed that with enough random measurements, it can be replaced by a simpler trace minimization. This holds since trace minimization, combined with the fact that $X$ is a semi-positive definite matrix, is equivalent to an $L_{1}$ norm minimization, which is widely known to promote sparsity~\cite{becker2011templates}. In turn, rank minimization is equivalent to $L_{0}$ minimization, which minimizes for sparse fitting. 

Thus, the phase retrieval procedure is cast so that we recover a matrix $\tilde{X}$ from the semidefinite optimization
\begin{equation*}
\begin{aligned}
& \underset{\tilde{X}}{\text{minimize}}
& & \operatorname{Tr}(\tilde{X}) \\
& \text{subject to}
& & \operatorname{Tr}(A_{n}^{(k)} \tilde{X}) = \overline{y}_{n}^{(k)}, \quad n \in \{ 1, \ldots, N \}, \quad k \in \{ 1, \ldots, K \} . \\
& & & \tilde{X} \succeq 0
\end{aligned} 
\end{equation*}

For a complete unitary measurement, summing the output intensities for any single setting determines \(\operatorname{Tr}(\widetilde X)=\|\mathbf{x}\|_2^2\). Consequently, the trace objective attains the same value for all feasible matrices. Exact recovery is achieved only if the measurement constraints admit \(\mathbf{x}\mathbf{x}^\dagger\) as the unique positive semidefinite solution. Under this condition, the principal eigenvector leads to the normalized input up to a global phase. Noisy measurements require extra considerations, which we discuss next.

\subsection*{Numerical test and noise analysis}
\label{sec:numerical}
The reconstructed signals $\tilde{\textbf{x}}$ are compared to the corresponding target $\textbf{x}$ via the dissimilarity measure
$$ d(\mathbf{x},\tilde{\mathbf{x}})=1-\frac{ \vert\langle \mathbf{x},\tilde{\mathbf{x}} \rangle\vert}{\Vert \mathbf{x}\Vert \Vert \tilde{\mathbf{x}}\Vert} , $$
which is invariant for signals that differ by a global constant ($U(1)$ invariant). We numerically assess the performance of the PhaseLift algorithm by comparing reconstructed signals against randomly sampled ground truths. For this evaluation, ideal unitary mixers with varying port counts $N$ are modeled using the discrete fractional Fourier transform~\cite{Wei16,zelaya2024goldilocks,zelaya2024integrated} as the passive layer $F$. The numerical results are summarized in Fig.~\ref{fig:F2}\textbf{b} for various port sizes $N$ and projection counts $K$. For consistency, the same set of 1,000 target signals (ground truth) is used for each $N$ as $K$ is swept. Notably, for an ideal 10-port device, the dissimilarity drops as low as $10^{-10}$ with only $K=4$ projections.

We next test the proposed 10-port device by using the transmission matrix of the standalone $F$ layer, previously characterized and shown in Fig.~\ref{fig:F1}\textbf{e}, in the low-depth unitary mixer in Eq.~\ref{eq:u_mixer}. Several sets of 20 random phases $\Phi^{(k)}$ are sampled from a normal distribution $\mathcal{N}(\mu=0,\sigma=\pi)$, which are subsequently used as the active elements in the unitary mixer. We generate a set of 1000 normalized, complex-valued 10-dimensional random vectors $\mathbf{x}$ that serve as the ground truth for reconstruction. The semidefinite optimization is run to reconstruct each target using mixing layers with different numbers of layers, $K\in\{2,\ldots,6\}$. 

In the noiseless ten-port benchmark of Fig.~\ref{fig:F2}\textbf{c}, a sample space of the 1,000 test random signals exhibited larger reconstruction errors at \(K=4\). At \(K=5\), corresponding to 50 scalar intensity measurements, the typical dissimilarity was approximately \(10^{-10}\). Increasing to \(K=6\) produced little further improvement for this ensemble. Although $K=4$ introduces a small number of outliers, the performance remains viable if specific error tolerances are acceptable.

In real-world scenarios, measurements are subject to unavoidable noise from electrical and thermal sources, among other effects, which must be accounted for in the signal reconstruction process. In this regard, the hard constraint $\textnormal{Tr}(A_{n}^{(k)}\tilde{X})=\overline{y}_{n}^{(k)}$ should be relaxed and introduced in the FOM rather than as a constraint. Indeed, there are several ways to achieve the latter, and we focus on a conventional least-squares fitting of the noisy measurement by using the semidefinite optimization
$$\min_{\tilde{X} \succeq 0} J(\tilde{X};\lambda),$$
where we use the FOM
\begin{equation}
J(\tilde{X};\lambda) = \frac{1}{2} \sum_{n=1}^{N} \sum_{k=1}^{K} \left( \operatorname{Tr}(A_n^{(k)}\tilde{X}) - \overline{y}_n^{(k)} \right)^2 + \lambda \operatorname{Tr}(\tilde{X}) \quad \tilde{X} \succeq 0 ,
\label{eq:PL_noisy}
\end{equation}
where $\lambda>0$ is a regularization parameter that controls the contribution of the penalization term.

We evaluated the robustness of the reconstruction scheme using the same mixing layers as the ideal case, but with additive random noise introduced to the original signals. The noisy signal is modeled as $\mathbf{x}^{(\textnormal{noise})} = \mathbf{x} + \eta \mathbf{r}$, where $\eta$ represents the noise strength and $\mathbf{r} \in \mathbb{C}^{N}$ is a complex-valued random vector sampled from the standard normal distribution $\mathcal{N}(0, 1)$. We examined perturbation strengths of $\eta = 10^{-2}$ and $\eta = 10^{-3}$ across the same sample of 1000 targets used in the noiseless scenario. Fig.~\ref{fig:F2}\textbf{d} summarizes the results, showing the error between the reconstructed and original targets. While the reconstruction error increases relative to the noiseless baseline, increasing the number of unitary projections to $K=8$ yields a visible improvement, capping the error at approximately $10^{-2}$ for both perturbation strengths.

Beyond source perturbations on the input vector $\mathbf{x}$, dominant hardware errors in physical microwave devices arise within the cascaded circuit layers and at the power detectors. To model these physical error mechanisms, we performed a 1,000-trial Monte Carlo robustness analysis incorporating $1\%$ mode-dependent sensing-matrix loss perturbations and $1\%$ additive power-detector intensity noise. See Methods and Supplementary Section~\ref{sec:S2} for the perturbation model and full details. Under $1\%$ sensing matrix loss perturbation alone, the median batch distance $d(\mathbf{x},\tilde{\mathbf{x}})$ drops from $5.24 \times 10^{-4}$ at $K=5$ to $2.01 \times 10^{-4}$ at $K=8$; under $1\%$ power detector noise, the median error decreases from $7.28 \times 10^{-4}$ ($K=5$) to $2.26 \times 10^{-4}$ ($K=8$); and when both sensing matrix and detector noises act simultaneously, the median error improves from $1.17 \times 10^{-3}$ at $K=5$ down to $4.34 \times 10^{-4}$ at $K=8$ (Supplementary Table~\ref{tab:monte_carlo}).

Finally, to visualize the impact of the large dissimilarity values, we compare the components of the ground truth signals $\mathbf{x}$ with the corresponding reconstructions $\tilde{\mathbf{x}}$ for the outliers identified at $K=4$ (Fig.~\ref{fig:F2}\textbf{c}). Fig.~\ref{fig:F2}\textbf{e} shows the three outliers with the greatest dissimilarity. Although this dissimilarity ranges from $10^{-3}$ to $10^{-2}$, the reconstructed signals remain faithful to the ground truth.

% --------------------------------------------------------------------------

\subsection*{Hardware and software reconstruction workflow}

\begin{figure}[t!]
    \centering
        \includegraphics[width=0.95\linewidth]{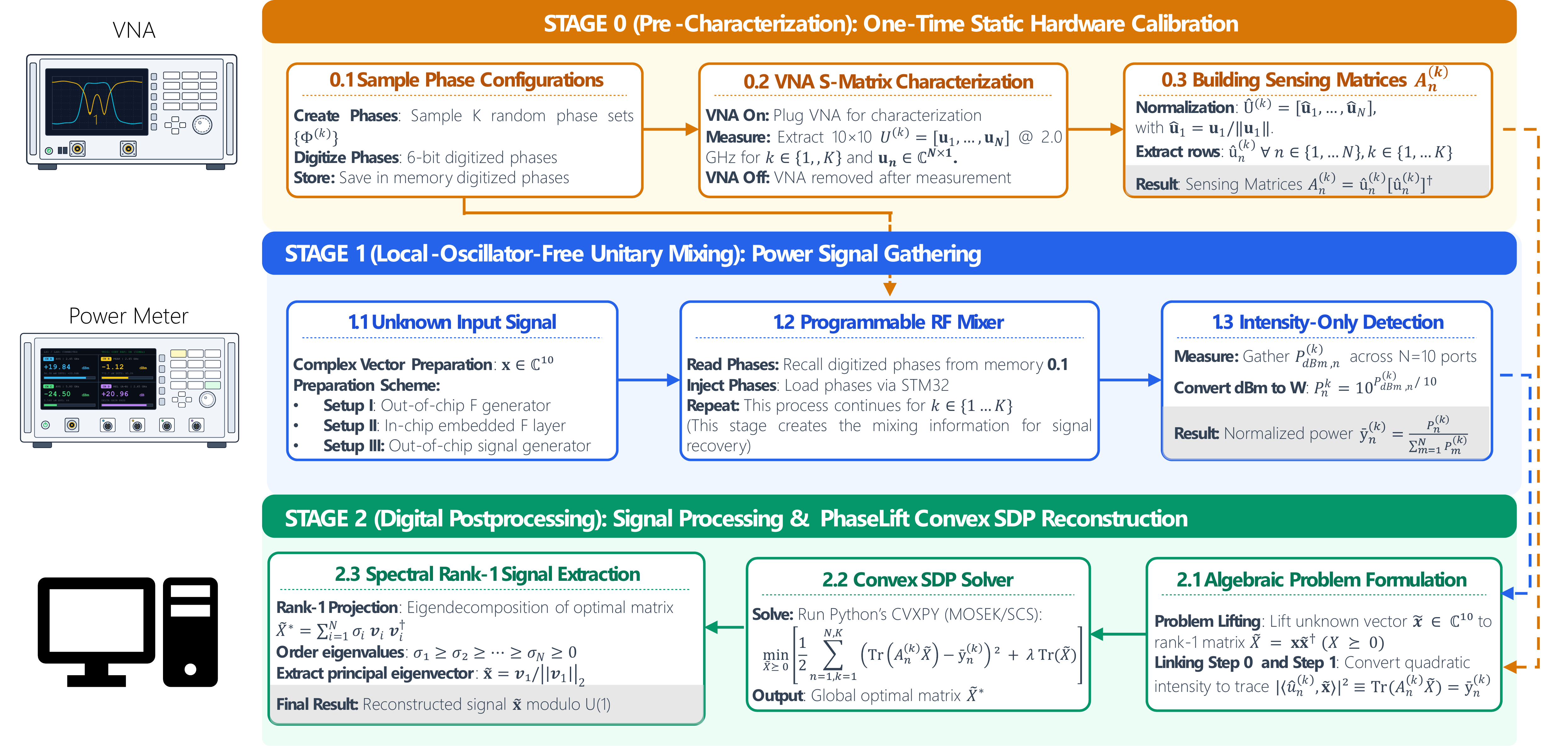}
    \caption{\textbf{Workflow for LO-free RF signal reconstruction via PhaseLift convex optimization.} 
    \textbf{Stage 0 (Calibration):} A VNA performs a one-time characterization of the $10 \times 10$ forward scattering matrices $U^{(k)}$ at $2.0\text{ GHz}$ across $K$ random 6-bit phase configurations $\{\Phi^{(k)}\}_{k=1}^{K}$.
    \textbf{Stage 1 (LO-free Intensity Measurement):} An unknown complex input $\mathbf{x} \in \mathbb{C}^{10}$ passes through the programmable unitary RF mixer under the $K$ stored configurations, while a power meter records normalized intensity-only outputs $\bar{y}_n^{(k)}$ across $N=10$ ports.
    \textbf{Stage 2 (Signal Reconstruction):} Using the pre-computed sensing matrices $A_n^{(k)}$ and measurements $\bar{y}_n^{(k)}$, phase retrieval is lifted to a rank-1 PSD matrix $\tilde{X} = \mathbf{x}\mathbf{x}^\dagger \succeq 0$. Solving a regularized trace-norm SDP (\texttt{CVXPY}/\texttt{SCS}) results in $\tilde{X}^*$, whose principal eigenvector recovers $\tilde{\mathbf{x}}$ up to a global $\mathrm{U}(1)$ phase.
    % \textbf{Stage 0} involves a one-time static hardware calibration with $K$ sets of randomly distributed 6-bit digitized phase configurations $\{\Phi^{(k)}\}_{k=1}^{K}$. A vector network analyzer (VNA) characterizes the $10 \times 10$ forward scattering matrices $U^{(k)}$ at $2.0\text{ GHz}$. This calibration is performed once and enables the characterization of any number of input signals $\mathbf{x}\in\mathbb{C}^{10}$. In \textbf{Stage 1}, unknown complex input vectors $\mathbf{x} \in \mathbb{C}^{10}$ are injected into the programmable unitary RF mixer, which sequentially applies the $K$ pre-stored phase configurations. A power meter records the resulting intensity-only outputs across $N=10$ ports and converts the readings to normalized linear power measurements $\bar{y}_n^{(k)}$. Lastly, in \textbf{Stage 2}, by combining the pre-computed sensing matrices $A_n^{(k)}$ and normalized power measurements $\bar{y}_n^{(k)}$, the quadratic phase-retrieval problem is lifted to a rank-1 positive semidefinite matrix $\tilde{X} = \mathbf{x}\mathbf{x}^\dagger \succeq 0$. A regularized trace-norm semidefinite program (SDP) is formulated in Python's \texttt{CVXPY} and solved via the Splitting Conic Solver (\texttt{SCS}) to find the globally optimal matrix $\tilde{X}^*$, followed by spectral rank-1 projection to extract the principal eigenvector and recover the complex signal $\tilde{\mathbf{x}}$ up to a global $\mathrm{U}(1)$ phase factor.
    }
    \label{fig:WF}
\end{figure}

To connect the theoretical PhaseLift framework with the current physical microwave platform, we establish a hardware-software architecture and illustrate it schematically in Fig.~\ref{fig:WF} %(see the corresponding algorithm is included in Algorithm~S1 of the Supplementary Information
. This workflow distinguishes three main stages, namely, a one-time phase and intensity hardware characterization, an LO-free intensity detection of the processed signal to be reconstructed, and convex digital post-processing.

% -----

\textbf{Stage 0 (Pre-Characterization and One-Time Static Hardware Calibration).} Prior to signal recovery, the programmable unitary mixer undergoes a single static calibration. First, $K$ distinct phase configurations $\{\Phi^{(k)}\}_{k=1}^{K}$ are randomly sampled, quantized to match the 6-bit resolution of the digital phase shifters, and stored for subsequent use. A calibrated vector network analyzer (VNA) is then connected to the device to extract the complete $N \times N$ ($N=10$) complex transmission matrices $U^{(k)}:= U(\Phi^{(k)})$ at the target operational frequency of $2.0\text{ GHz}$ for each phase configuration $k \in \{1, \dots, K\}$. After this one-time calibration step, the VNA is no longer needed for phase measurements and may be replaced with a power meter or integrated RF power detectors for subsequent arbitrary signal reconstruction. %For simplicity in the experimental setup, and without loss of generality, we retained the VNA and used it solely to record power.

Due to inherent insertion losses, reflections, and port-to-port crosstalk in the physical microwave network, the experimentally measured transmission matrices $U^{(k)}$ deviate from ideal unitarity (Supplementary Section~\ref{sec:S1} and Table~\ref{tab:metrics}). To compensate for overall insertion loss and standardize the sensing operators, each measured matrix $U^{(k)}=\left( \mathbf{u}_{1}^{(k)} , \ldots, \mathbf{u}_{N}^{(k)} \right)$, with $\mathbf{u}_{n}^{(k)}$ the $n$-th column of the $k$-th phase setting, is column-wise normalized as
\begin{equation}
    \hat{U}^{(k)}=\left(\hat{\mathbf{u}}_{1}^{(k)},\ldots,\hat{\mathbf{u}}_{N}^{(k)}\right), \quad  \hat{\mathbf{u}}_{n}^{(k)}=\frac{\mathbf{u}_{n}^{(k)}}{\Vert \mathbf{u}_{n}^{(k)} \Vert} , \quad k \in \{1, \dots, K\},
    \label{eq:frobenius_norm}
\end{equation}
From each $\hat{U}^{(k)}$, we extract the $n$-th row $[\hat{\mathbf{u}}_n^{(k)}]^\dagger$ for $n \in \{1, \dots, N\}$ and pre-compute the calibrated rank-1 positive semidefinite sensing matrices
\begin{equation}
    A_n^{(k)} = \hat{\mathbf{u}}_n^{(k)} \left[\hat{\mathbf{u}}_n^{(k)}\right]^\dagger, \quad n \in \{1, \dots, N\}, \quad k \in \{1, \dots, K\}.
    \label{eq:calibrated_sensing_matrix}
\end{equation}
This accounts for hardware imperfections and  static amplitude and phase imbalances prior to further optimization.

\textbf{Stage 1 (LO-Free Mixing and Power Signal Measurements).} During active operation, an unknown complex-valued spatial signal $\mathbf{x} \in \mathbb{C}^{10}$ is prepared via an out-of-chip passive $F$ generator (Setup I), an in-chip embedded $F$ layer (Setup II), or an external multi-port signal generator (Setup III) and injected into the input ports of the programmable mixer. An embedded STM32 microcontroller sequentially recalls the $K$ pre-stored 6-bit phase configurations from Step 0 and drives the phase-shifter arrays across $k \in \{1, \dots, K\}$, mixing the phase and amplitude information of $\mathbf{x}$ across all output channels.

For each projection $k$, a multi-channel power meter records the time-averaged logarithmic power levels $P_{\mathrm{dBm}, n}^{(k)}$ (in $\text{dBm}$) across the $N=10$ output ports. For experimental convenience, and without loss of generality, we retained the VNA in power-only mode, discarding all phase information. These raw readings are converted into linear power values $P_n^{(k)}$ and normalized by the total output power captured during the $k$-th projection, $\bar{y}_n^{(k)} = P_n^{(k)}/( \sum_{m=1}^{N} P_m^{(k)})$.

\textbf{Stage 2 (Digital Postprocessing and PhaseLift Convex SDP Reconstruction).} In the digital backend, the pre-computed sensing matrices $A_n^{(k)}$ from Stage 0 and the normalized intensity vectors $\bar{y}_n^{(k)}$ from Stage 1 are used to solve the noise-aware regularized trace-minimization semidefinite program (SDP) in Eq.~\eqref{eq:PL_noisy}, implemented in Python using the \texttt{CVXPY} convex modeling language~\cite{diamond2016cvxpy, agrawal2018rewriting}. \texttt{CVXPY} reformulates both the objective and the Hermitian positive semidefinite constraint ($\tilde{X} \succeq 0$) as a standard convex cone program. The resulting problem is solved numerically using the Splitting Conic Solver (\texttt{SCS})~\cite{odonoghue2016conic}, which employs an operator-splitting approach based on the alternating direction method of multipliers (ADMM), to obtain the globally optimal matrix $\tilde{X}^*$. Alternatively, the problem formulation is compatible with interior-point solvers such as \texttt{MOSEK}~\cite{nemirovski2008interior, roos2005interior}.

Because experimental measurement noise and 6-bit phase quantization perturbations can induce small non-zero sub-leading eigenvalues in the optimal matrix $\tilde{X}^*$, we perform a final spectral rank-1 projection to extract the underlying vector estimate. Specifically, we compute the spectral eigendecomposition of the Hermitian positive semidefinite optimum $\tilde{X}^*$ as
\begin{equation}
    \tilde{X}^* = \sum_{i=1}^{N} \sigma_i v_i v_i^\dagger, \qquad \sigma_1 \ge \sigma_2 \ge \dots \ge \sigma_N \ge 0,
    \label{eq:spectral_decomp}
\end{equation}
where $\{\sigma_i\}_{i=1}^{N}$ are the ordered non-negative eigenvalues and $\{v_i\}_{i=1}^{N}$ are the corresponding orthonormal eigenvectors. The reconstructed complex signal $\tilde{\mathbf{x}}$ is extracted from the principal eigenvector $v_1$ associated with the dominant eigenvalue $\sigma_1$, $\tilde{\mathbf{x}} = \frac{v_1}{\|v_1\|_2}$, recovering the signals uniquely modulo $\mathrm{U}(1)$. 

For component-wise numerical benchmarking against a known ground-truth vector $\mathbf{x}$, we remove the global $\mathrm{U}(1)$ phase offset via inner-product alignment: $\tilde{\mathbf{x}}_{\mathrm{aligned}} = \tilde{\mathbf{x}} \exp\!\big(-i \arg(\langle \mathbf{x}, \tilde{\mathbf{x}} \rangle)\big)$. In experimental settings where the ground-truth signal is unknown, this alignment step is omitted without affecting the final result.

% --------------------------------------------------------------------------
\subsection*{Signal reconstruction via microwave unitaries}
\label{sec:reconstruction}
% -----
\begin{figure}[t!]
    \centering
        \includegraphics[width=0.85\linewidth]{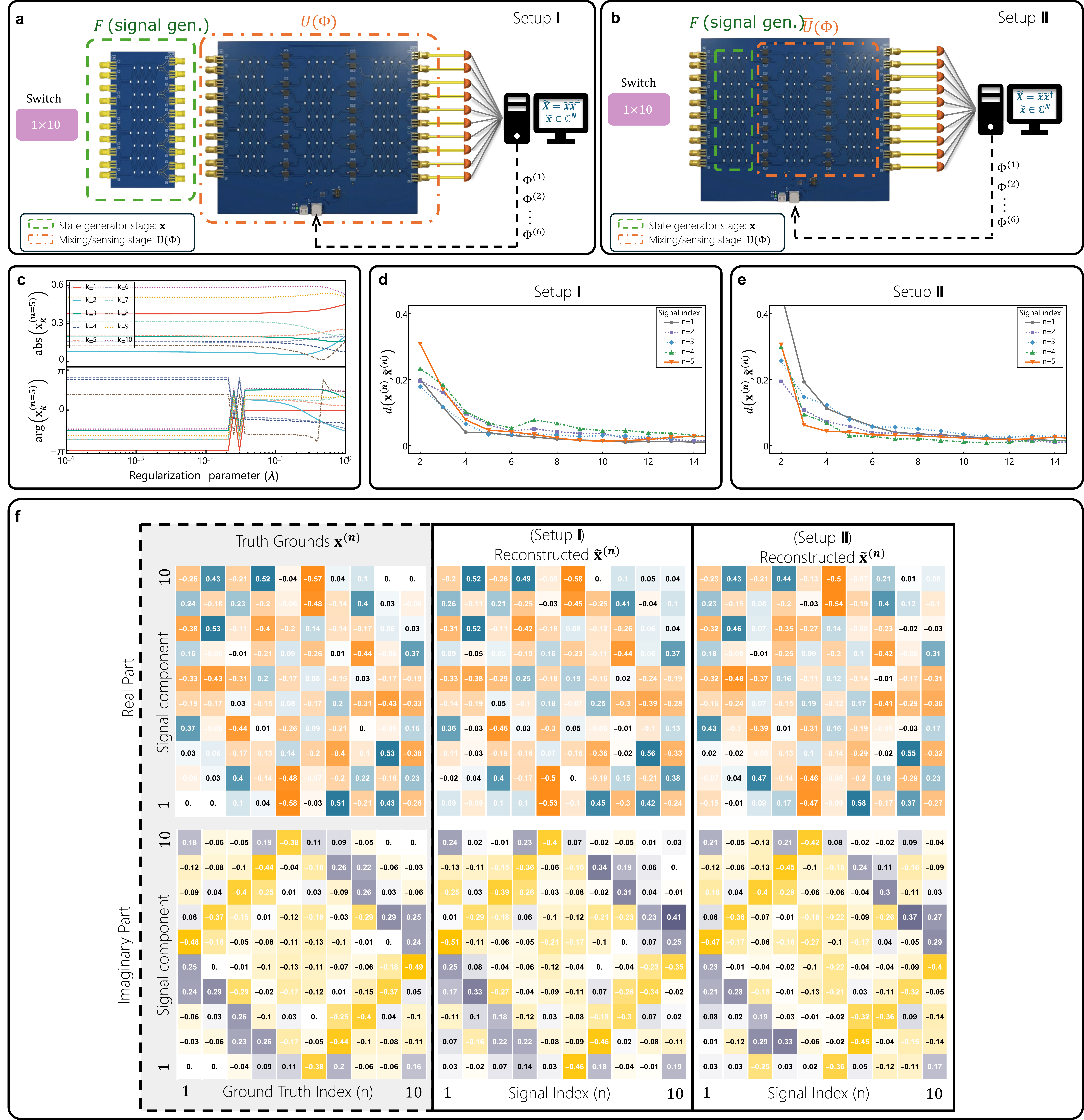}
    \caption{\textbf{Experimental setup and signal reconstruction.} 
    \textbf{a-b} 
    Schematic of the experimental setup used in the signal reconstruction approach. This is divided into out-of-chip (Setup~I) and in-chip (Setup~II) state generation.
    \textbf{c}
    Reconstruction convergence as a function of the regularization parameter $\lambda$ in Eq.~\eqref{eq:PL_noisy} for the input signal $\mathbf{x}^{(5)}$. Norm (top) and phase (bottom) components are shown to illustrate the stability of the reconstruction scheme.
    \textbf{d-e}
    Signal reconstruction dissimilarity $d(\mathbf{x}^{(n)},\tilde{\mathbf{x}}^{(n)})$ using the setup I (\textbf{d}) and setup II (\textbf{e}) for five of the samples generated at the passive layer $F$. Plots are shown for different numbers of projections $K$.
    \textbf{f} 
    Real and imaginary parts of the input states $\mathbf{x}^{(n)}$ and the reconstructed signals $\tilde{\textbf{x}}^{(n)}$ from Setup I and II using $K=6$ projections. For comparison, we normalized all signals and factored out the global phase in each state reconstruction.}
    \label{fig:F3}
\end{figure}
% -----

Following our numerical assessment, we experimentally validate the reconstruction scheme using the fabricated 10-port programmable microwave network (Fig.~\ref{fig:F1}\textbf{d}). To generate the 10-dimensional signal required for reconstruction, we utilized the standalone power-divider network as a state generator (Setup I). By exciting one input, we generated distinct 10-dimensional vectors. We used the previously characterized $F$ layer (Fig.~\ref{fig:F1}\textbf{e}) to determine the signals to be reconstructed, establishing a benchmark for accuracy estimation. Fig.~\ref{fig:F3}\textbf{a} illustrates the operational scheme, including input-state generation and mixing-layer stages.

To cross-verify the reconstruction performance and avoid calibration circularity, we propose a second operational scheme, henceforth referred to as Setup~II. Since the microwave unitary device $U(\Phi)$ incorporates a passive layer $F$ at the input, we can use such a passive layer as an embedded state-generation stage. By doing so, the signal projection is now performed by the modified unitary mixer
\begin{equation}
\overline{U}(\Phi^{(k)}):=F P(\Phi^{(k;2)}) F P(\Phi^{(k;1)}) .
\label{eq:interlaced}
\end{equation}
This modified mixer relates to the original one used in Setup~I through the relation $U(\Phi)=\overline{U}(\Phi)F$. Because the theoretical predictions in Fig.~\ref{fig:F1}\textbf{e} agreed with the experimental values at $2.0$ GHz, we reconstructed the new mixing unitary $\overline{U}(\Phi)$ from the predictions alone. Fig.~\ref{fig:F3}\textbf{b} illustrates the corresponding operational scheme.

For both Setup I and II, we excite the $n$-th input of the signal-generation stage to generate the ten-dimensional input signal $\mathbf{x}^{(n)}$ and excecute the three-stage workflow in Fig.~\ref{fig:WF} using the normalized mixing transfer matrices $\{U^{(k)}\}_{k=1}^{K}$ (Setup I) and $\{\bar{U}^{(k)}\}_{k=1}^{K}$ (Setup II). To determine the optimal regularization parameter $\lambda$ for the FOM in Eq.~\eqref{eq:PL_noisy}, we set the input to $n=5$ and swept $\lambda$ over the interval $[10^{-5}, 1]$. Because $\lambda$ is a computational hyperparameter independent of data acquisition, this parameter sweep can be performed entirely in post-processing without increasing the experimental burden. Fig.~\ref{fig:F3}\textbf{c} illustrates how the norm and phase of the reconstructed signal vary with $\lambda$. We found $\lambda=10^{-3}$ to yield robust reconstructions and adopted this value for all subsequent signals.

To evaluate convergence, we used Setup I and Setup II to reconstruct signals generated by layer $F$ across varying numbers of projections $K$. The transmission matrices for 15 6-bit-discretized projections were pre-characterized, and each state was reconstructed via Eq.~\eqref{eq:PL_noisy} with $\lambda=10^{-3}$. Figs.~\ref{fig:F3}\textbf{d}-\textbf{e} illustrate the results for Setups I and II, respectively. At $K=6$ projections, the maximum dissimilarity values are 0.053 for Setup I and 0.059 for Setup II. Although increasing $K$ further reduces the dissimilarity, the improvements beyond $K=6$ are minimal. Notably, Setup II performs better with higher projection counts, likely due to the full integration of the state generator and mixer stages. This integration minimizes impedance mismatches and parasitic losses associated with the interconnects in Setup I.

Fig.~\ref{fig:F3}\textbf{f} summarizes the reconstruction performance for both experimental setups at $K=6$ projections. The input states $\mathbf{x}^{(n)}$, generated by the passive layer $F$, and their reconstructed counterparts $\tilde{\mathbf{x}}^{(n)}$ at 2.0 GHz are normalized and represented by their real and imaginary components. The results demonstrate an excellent match between the measured ground truth and the reconstructed signals, with the real and imaginary components showing high fidelity across all tested states.

\begin{figure}[t]
    \centering
    \includegraphics[width=0.85\linewidth]{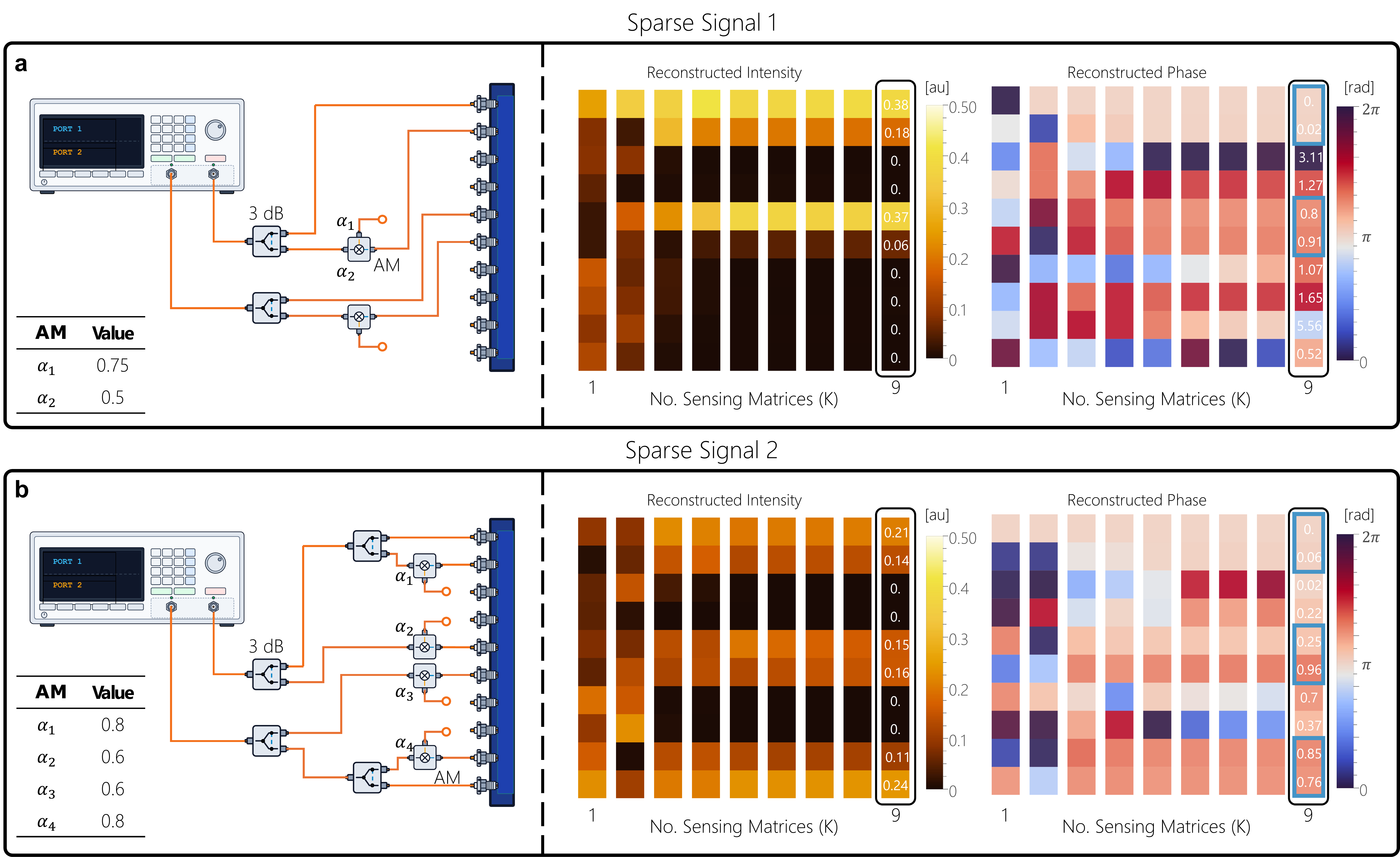}
        \caption{\textbf{Experimental reconstruction of sparse complex-valued signals (Setup III).} Sparse Signal 1 (\textbf{a}) and Signal 2 (\textbf{b}), comprising 4 and 6 excited ports, respectively. The left panels show schematics of the external excitation networks, featuring a two-port RF signal generator, 3\,dB power splitters, and amplitude modulators. The middle and right panels display the reconstructed signal intensity and phase across all 10 ports as a function of the number of sensing matrices $K \in \{1, \dots, 9\}$. The black-framed column highlights the converged reconstruction at $K = 9$, and blue boxes in the phase panels identify the reconstructed phases of the non-null signals.
    } 
    \label{fig:F6}
\end{figure}

%In Setups I and II, we reconstructed dense ten-dimensional signals generated by exciting individual ports of the passive power-divider network $F$. 
To complete the analysis, we introduce Setup III by deliberately generating sparse input signals, denoted Signal 1 and Signal 2, as illustrated in Fig.~\ref{fig:F6}. We use an external two-port RF signal generator, 3 dB power splitters, and amplitude modulators to construct input sparse vectors with independent off-chip RF hardware that completely decouples state generation from previously used components, providing additional verification without any calibration circularity. Moreover, sparse signals provide a physical test of the low-depth unitary mixer, where our architecture defined in Eq.~\eqref{eq:u_mixer} uses the leading passive layer $F$ to delocalize sparse excitations across all $N=10$ channels before active phase modulation. We evaluate two sparse configurations at 2.0 GHz: Sparse Signal 1 (Fig.~\ref{fig:F6}\textbf{a}), in which two 3 dB splitters and two amplitude modulators ($\alpha_1, \alpha_2$) excite 4 of the 10 input ports (ports 1, 2, 5, and 6), and Sparse Signal 2 (Fig.~\ref{fig:F6}\textbf{b}), in which a cascaded network of four 3 dB splitters and four amplitude modulators ($\alpha_1$–$\alpha_4$) excites 6 of the 10 ports (ports 1, 2, 5, 6, 9, and 10) with distinct amplitudes and path-induced phase offsets.

Both sparse states are recovered using the same noise-aware PhaseLift SDP scheme with $\lambda = 10^{-3}$. The evolution of the reconstructed intensity and phase components is recorded while sweeping the number of sensing matrices from $K = 1$ to $K = 9$, shown in Fig.~\ref{fig:F6}\textbf{a–b} (middle and right panels). For $K \le 3$, the recovered intensities and phases oscillate between projections. However, when $K$ reaches $5$–$6$ projections, the reconstructed components stabilize and show negligible variation up to $K = 9$. This threshold on $K$ is consistent with the one observed for dense signals in Setups I and II. 

At $K = 9$, the unexcited channels are suppressed to the measurement noise floor ($\le 0.03$ for ports 3, 4, 7–10 in Sparse Signal 1, and $\le 0.01$ for ports 3, 4, 7, and 8 in Sparse Signal 2). Note that the reconstructed phases converge consistently in the reconstructed channels with non-negligible intensities (marked in blue on the right panels of Fig.~\ref{fig:F6}). In contrast, the persistent phase fluctuations observed at the unexcited ports across $K$ are expected, since the phase of a zero-amplitude channel is undefined in the presence of experimental noise.

The complex inputs to Setup~III were not measured independently. Therefore, the nominal source and modulator settings were used to estimate the two input states. The 1-to-2 port splitters exhibit a nominal 3.2\,dB splitting ratio with output signals in phase. Zero phase shift was assumed in the amplitude modulators, and the equal-power source outputs were set with a programmed relative phase $q=e^{i\pi/4}$ to yield the unit-norm reference states
\begin{equation}
\begin{aligned}
\mathbf{x}_{1}^{\mathrm{ideal}}
  &= \frac{1}{\sqrt{45}}(4,3,0,0,4q,2q,0,0,0,0)^{\mathsf T},\\
\mathbf{x}_{2}^{\mathrm{ideal}}
  &= \frac{1}{\sqrt{118}}
     (5,4,0,0,3\sqrt{2},3\sqrt{2}\,q,0,0,4q,5q)^{\mathsf T}.
\end{aligned}
\end{equation}
At $K=9$, the reconstructions shown in Fig.~\ref{fig:F6} accurately recover all four excited ports of Signal~1 and all six of Signal~2. For these ports, the normalized intensities deviate from the ideal values by less than $0.03$ in absolute terms. With port~1 as the phase reference, the largest observed phase deviations are approximately $0.12$\,rad for Signal~1 (port~6) and $0.25$\,rad for Signal~2 (port~5). In Signal~1, ports~5 and~6 share the same source output and splitter; however, the reconstructed phase on the modulated branch exceeds that on the unmodulated branch by $0.11$\,rad, which is consistent with a small insertion phase in the amplitude modulator. In Signal~2, the two largest phase deviations occur at ports~5 and~6, with $0.25$ and $0.17$\,rad, respectively. This deviation may result from these paths each traversing one fewer splitter than the other excited paths. This observation aligns with differences in electrical length among the RF paths and with modulator insertion phase. However, reconstruction alone cannot distinguish their individual contributions; it captures only the overall effect.

To compare convex reconstruction performance with non-convex alternatives, Wirtinger Flow was also benchmarked using the same Setup III sensing matrices and intensity measurements (Supplementary Section~\ref{sec:S4} and Table~\ref{tab:benchmark}). Although PhaseLift remains the primary solver due to its elimination of initialization sensitivity even at low projection counts ($K \le 4$), Wirtinger Flow converges to the same solution for $K \ge 5$ while requiring $\mathcal{O}(N)$ memory and achieving a $4.2\times$ to $6.8\times$ runtime speedup. These results confirm that the analog front-end is compatible with non-convex post-processing.

% --------------------------------------------------------------------------
\section*{Conclusions}

We have demonstrated a hardware-aware approach to phase retrieval that overcomes the fundamental limitations of traditional architectures and iterative solvers. By using a programmable unitary mixer, our hybrid hardware-software architecture bypasses the need for local oscillators, enabling energy-preserving signal reconstruction with lower power consumption and lower device complexity. Unlike heuristic methods such as the Gerchberg-Saxton algorithm, which are prone to local minima, the PhaseLift-compatible formulation provides a convex optimization landscape free of local minima, achieving signal recovery with a projection count consistent with $\mathcal{O}(N \log N)$ measurement scaling. Crucially, this platform enables the simultaneous reconstruction of signal intensity and phase without requiring independent characterization of the input intensity.

Experimental validation using a fabricated 10-port device confirms the robustness of this approach across various signal profiles. Our results indicate that, even under noisy conditions, the reconstructed signal converges after approximately six random projections. Benchmarking against previously characterized input counterparts confirms the high fidelity of the reconstruction and the practical reliability of the hardware-software interface. The lifting procedure, which transforms vector recovery into an $N \times N$ matrix problem, introduces a computational trade-off for high-dimensional signals. The unitary architecture mitigates the physical acquisition burden by capturing $N$ measurements simultaneously while requiring only $2N$ programmable phase shifters ($M=2$ active layers) rather than the $N(N+1)$ phase shifters of universal unitary meshes. For applications where $N$ remains relatively low, such as direction-of-arrival estimation and phased-array calibration, the computational overhead is negligible compared to the gains in accuracy and speed. Consequently, this programmable unitary architecture offers a compact, robust solution for real-time microwave signal processing.

As a proof of concept, this work establishes the feasibility of programmable microwave hardware front-ends for PhaseLift-based signal reconstruction. Future implementations could substantially reduce the system footprint and enhance scalability through the direct integration of power detection within the microwave network. Embedding compact diode-based or CMOS RF power detectors at the output ports of the programmable unitary mixer would enable direct intensity measurements, bypassing the need for external instrumentation, such as vector network analyzers, during operation. Furthermore, co-integrating passive power dividers, programmable phase shifters, and power detectors using CMOS-compatible RF technologies offers a promising route toward a fully monolithic implementation. Beyond reducing the physical footprint, such integration could mitigate parasitic effects associated with external interconnects, improve phase stability and calibration repeatability, and facilitate scaling to higher-dimensional systems.

Importantly, the proposed architecture enables hardware and algorithmic scalability to be addressed independently. Although the convex PhaseLift framework provides a robust, initialization-free approach to signal reconstruction in moderate-dimensional systems, the same programmable unitary front-end is compatible with computationally efficient non-convex algorithms, such as Wirtinger Flow (Supplementary Section~\ref{sec:S4}). This flexibility provides a pathway towards substantially higher port counts ($N \gg 10$) without requiring a fundamental redesign of the underlying hardware architecture. More broadly, the combination of monolithic microwave integration and algorithm-independent intensity acquisition establishes a versatile hardware–software framework for scalable, potentially real-time multidimensional signal reconstruction, with prospective applications in massive MIMO communications, large-scale phased arrays, high-resolution microwave sensing, and radar systems.

\section*{Methods}

\subsection*{Unitary RF random projector}
Theoretically, the proposed RF unitary mixer that creates pseudo-random projections is modeled as an interleaved architecture of passive power dividers ($F$) and programmable phase-shifter layers ($P(\Phi^{(k,m)})$) \cite{keshavarz2025programmable}. More explicitly, the propagator is represented by a low-depth architecture, representable in terms of the $N$-dimensional unitary $U(N)$ matrix \cite{keshavarz2025programmable, zelaya2024goldilocks}:
\begin{equation}
U(\Phi^{(k)}) = F P(\Phi^{(k,2)}) F P(\Phi^{(k,1)}) F, \qquad P(\Phi^{(k,m)}):=\textnormal{diag}\left( e^{i \phi_{1}^{(k,m)}}, \ldots, e^{i \phi_{N}^{(k,m)}} \right),
\label{eq:u_mixer}
\end{equation}
where the unitary behavior follows from the power-conserving nature of $F$ and the structure of the phase shifter layer, which takes the form $\Phi^{(k)}=\{\phi_{n}^{(k,m)}\}_{n=1,m=1}^{N,M=2}$, $m\in\{1,2\}$, and $k\in\{1,\ldots,K\}$. Here, $K$ denotes the maximum number of programmable phases used in the convex optimization process. The proposed architecture can generate as many random projections as required, provided that the tunable phases $\phi^{(k,m)}$ are sampled from a random distribution \cite{zelaya2025integrated}.

\subsection*{System fabrication, assembly, and operation process}
The phase-retrieval device consists of two principal modular units: passive 3-dB branched-line power dividers~\cite{IC_3db}, routed using standard microstrip transmission lines on FR4 substrates, optimized for a 2 GHz center frequency with a 200 MHz operational bandwidth. The digital phase shifter units are arranged in an array order, each controlled independently to achieve precise phase manipulation across the full $2\pi$ range \cite{IC_6bit_PS}. All RF components were fabricated using conventional PCB manufacturing processes with high-frequency laminate materials selected to minimize dielectric losses and maintain signal integrity at microwave frequencies. The standalone units were assembled on custom-designed PCBs and interconnected via SMA connectors to maintain consistent impedance matching and low insertion loss throughout the cascaded network. Special attention was paid to layout symmetry and isolation to reduce crosstalk and maintain phase coherence.

A low-power STM32 microcontroller unit was embedded on the main control PCB to manage the settings of the 6-bit digital phase shifters~\cite{IC_6bit_PS}. The STM32 communicates with the phase shifter ICs via serial peripheral interface buses, enabling rapid and accurate reconfiguration of each phase element.

\subsection*{Simulation, characterization, and hardware calibration}
Electromagnetic simulations of the passive power-divider layer $F$ and the digital phase-shifter modules were performed using industry-standard software, such as CST Microwave Studio and ADS Momentum. These simulations informed layout optimizations to minimize insertion loss, phase imbalance, and unwanted coupling. System-level simulations validated the cascading theoretical phase and amplitude distributions of the architecture. RF characterization of the device prototype was performed using a VNA, calibrated over the 1.8-2.2 GHz frequency range, to verify insertion loss, return loss, phase accuracy, and bandwidth. 

Because the fabricated network inevitably deviates from strict theoretical unitarity due to physical insertion losses, reflections, and crosstalk, we quantitatively evaluated this deviation using the normalized Frobenius unitarity metric, the singular value condition number, and the normalized per-port power (Supplementary Section~\ref{sec:S1} and Table~\ref{tab:metrics}). By directly ingesting these experimentally extracted, non-ideal sensing matrices $U^{(k)}$ into our reconstruction algorithm, the system maintains high-fidelity reconstruction despite hardware imperfections. 

Once this calibration is complete, the VNA is no longer required, and subsequent measurements can be performed using standard power meters or embedded power detectors. For experimental convenience, and without loss of generality, the VNA was retained in the current setup and used in the following steps solely to record scalar power levels.

\subsection*{Monte Carlo robustness analysis}
To model sources of hardware error arising within the cascaded microwave circuit layers and at the power detectors, we executed a 1,000-trial Monte Carlo robustness simulation across projection counts $K \in \{5, 6, 7, 8\}$ that simultaneously perturbs both the sensing matrices $U^{(k)}$ and the measured output intensities $\overline{y}_{n}^{(k)}$. Mode-dependent insertion losses and calibration imperfections in the sensing matrices were modeled by left-multiplying each matrix $U^{(k)}$ with a random positive-definite loss filter $L_{\epsilon} = V D_{\epsilon} V^{\dagger}$, yielding $U_{\epsilon}^{(k)} = L_{\epsilon} U^{(k)}$, where $V$ is a Haar-random unitary matrix and $D_{\epsilon} = \operatorname{diag}(d_{1;\epsilon}, \dots, d_{N;\epsilon})$ has eigenvalues $d_{i;\epsilon} = 1 - \epsilon d_{\mathrm{noise}}$ with $d_{\mathrm{noise}} \sim \mathcal{U}(0,1)$. Setting $\epsilon = 0.174$ yields a $1\%$ average relative matrix perturbation $\|U^{(k)} - U_{\epsilon}^{(k)}\|_{2}^{2} / \|U^{(k)}\|_{2}^{2}$ while strictly ensuring $1 - \epsilon \le d_{i;\epsilon} \le 1$ so that no non-physical energy amplification occurs. Concurrently, the measured port powers were perturbed by additive detector noise $\overline{y}_{n;\delta}^{(k)} = \overline{y}_{n}^{(k)} + \delta \overline{y}_{\mathrm{noise}}$ with $y_{\mathrm{noise}} \sim \mathcal{U}(0,1)$ and $\delta = 0.01$ ($1\%$ noise strength). Full quantitative results are provided in Supplementary Section~\ref{sec:S2} and Table~\ref{tab:monte_carlo}.

%%=============================================================%%
%% Backmatter & Declarations
%%=============================================================%%
\backmatter

\section*{Declarations}

\begin{itemize}
    \item[] \textbf{Funding:} This project is supported by the U.S. Air Force Office of Scientific Research (AFOSR) Award\# FA9550-25-1-0200.\\
    \item[] \textbf{Competing interests:} The authors declare no competing interests.\\
    \item[] \textbf{Author contributions:} M.A.M. conceived the project and supervised the research. K.Z. developed the theoretical model, wrote the optimization algorithm, and performed the numerical validation. R.K. designed the analog circuit. R.K. and N.S. conducted the experimental characterizations and measurements. K.Z. wrote the original manuscript, and all authors contributed to reviewing and editing the final paper.\\
    \item[] \textbf{Data availability:} The datasets generated during and/or analyzed during the current study are available from the corresponding author on reasonable request.\\
\end{itemize}

%%=============================================================%%
%% References
%%=============================================================%%

%%=============================================================%%
%% Supplementary Information
%%=============================================================%%
\clearpage
\backmatterfalse
\setcounter{secnumdepth}{3}
\setcounter{section}{0}
\setcounter{subsection}{0}
\setcounter{figure}{0}
\setcounter{table}{0}
\setcounter{equation}{0}
\setcounter{algorithm}{0}
\renewcommand{\thesection}{S\arabic{section}}
\renewcommand{\thesubsection}{S\arabic{section}.\arabic{subsection}}
\renewcommand{\thefigure}{S\arabic{figure}}
\renewcommand{\thetable}{S\arabic{table}}
\renewcommand{\theequation}{S\arabic{equation}}
\renewcommand{\thealgorithm}{S\arabic{algorithm}}
\renewcommand{\bibnumfmt}[1]{[S#1]}
\renewcommand{\citenumfont}[1]{S#1}
\renewcommand{\refname}{Supplementary References}
\makeatletter
\@ifundefined{theHsection}{}{\renewcommand{\theHsection}{S\arabic{section}}}
\@ifundefined{theHsubsection}{}{\renewcommand{\theHsubsection}{S\arabic{section}.\arabic{subsection}}}
\@ifundefined{theHfigure}{}{\renewcommand{\theHfigure}{S\arabic{figure}}}
\@ifundefined{theHtable}{}{\renewcommand{\theHtable}{S\arabic{table}}}
\@ifundefined{theHequation}{}{\renewcommand{\theHequation}{S\arabic{equation}}}
\@ifundefined{theHalgorithm}{}{\renewcommand{\theHalgorithm}{S\arabic{algorithm}}}
\makeatother

\begin{center}
{\LARGE\bfseries Supplementary Information for\\[4pt]
Robust Phase Retrieval via Programmable Unitary Projections}\\[12pt]
{\normalsize Kevin Zelaya$^{1,\dagger,*}$, Rasool Keshavarz$^{2,\dagger}$, Negin Shariati$^{2}$, and Mohammad-Ali Miri$^{1,*}$}\\[6pt]
{\small $^{1}$Department of Electrical and Microelectronic Engineering, Rochester Institute of Technology, Rochester, New York 14623, USA\\
$^{2}$RF and Communication Technologies Research Laboratory, University of Technology Sydney, Sydney, Australia\\
$^{\dagger}$These authors contributed equally to this work.\quad $^{*}$Corresponding authors: \texttt{kzmeme@rit.edu}, \texttt{ali.miri@rit.edu}}
\end{center}
\vspace{12pt}

\section{Unitarity and Matrix Frame Bounds}
\label{sec:S1}
While theoretical PhaseLift recovery guarantees typically assume independent Gaussian random vectors \cite{SI_candes2013phaselift}, our programmable microwave hardware relies on structured random projections \cite{SI_keshavarz2025programmable, SI_zelaya2024goldilocks, SI_candes2015cdp, SI_gross2015partial, SI_kueng2017low, SI_zelaya2025integrated}. To quantitatively validate that our generated sensing matrices satisfy the injectivity and stability conditions required for exact phase retrieval, we evaluated the hardware's deviation from a strictly unitary operator.

In our physical 10-port microwave circuit, conductor and dielectric losses on the PCB substrate, SMA connector transitions, finite coupler isolation, port impedance mismatches, and state-dependent attenuation across the 6-bit digital phase shifters (MACOM MAPS-010163~\cite{SI_IC_6bit_PS}) cause the measured forward transmission submatrices $T^{(k)} \equiv S_{21}^{(k)} \in \mathbb{C}^{10 \times 10}$ to deviate from ideal unitarity, where the full scattering matrix is $S^{(k)} = \big[[S_{11}^{(k)}, S_{12}^{(k)}], [S_{21}^{(k)}, S_{22}^{(k)}]\big]$. Using the Vector Network Analyzer (VNA) at our $2.0\text{ GHz}$ operational frequency, we characterized the standalone passive layer $F$ and the forward transmission matrices $T^{(k)}$ of the microwave unit across the pre-programmed 6-bit phase configurations.

Because uniform bulk insertion loss simply rescales $T^{(k)}$ by a scalar factor $\alpha_{k} = \|T^{(k)}\|_{F}$ that is removed during Frobenius normalization $\hat{T} = T / \|T\|_{F}$, we quantify structural deviations from unitarity due to channel crosstalk, path-dependent losses, and phase unbalance via the unitarity deviation metric $\varepsilon_{U}(T)$, the singular value condition number $\kappa(T)$, and the normalized average power per port $P_{\mathrm{av}}(T)$, defined as
\begin{equation}
\varepsilon_{U}(T) = \frac{\|\hat{T}^{\dagger}\hat{T} - \mathbb{I}_{N}\|_{F}}{\sqrt{N}}, \qquad \kappa(T) = \frac{\sigma_{\max}(T)}{\sigma_{\min}(T)}, \qquad P_{\mathrm{av}}(T) = \mu(\mathbf{I}(T)) \pm \sigma(\mathbf{I}(T)),
\label{eq:unitarity_metrics}
\end{equation}
where $\sigma_{\min}$ and $\sigma_{\max}$ denote the minimum and maximum singular values of $T$, and $\mathbf{I}(T) = [I_{1}, \dots, I_{N}]$ represents the total power per input port ($I_{n}$ being the column energy of $|\hat{T}|^{2}$). For an ideal unitary matrix ($N=10$), the reference baseline values are $\varepsilon_{U}(T) = 0$, $\kappa(T) = 1$, and $P_{\mathrm{av}}(T) = 1/N = 0.1$. Table~\ref{tab:metrics} summarizes the experimentally characterized unitarity deviation metrics for the standalone passive layer $F$ and the pre-characterized transmission matrices $T^{(1)}\text{--}T^{(6)}$.

\begin{table}[htbp]
\caption{Experimental Unitary Deviation Metrics of the Standalone Passive Layer ($F$) and Pre-Characterized Transmission Matrices ($T^{(k)}$) at $2.0\text{ GHz}$}
\label{tab:metrics}
\footnotesize
\setlength{\tabcolsep}{4pt}
\begin{tabular}{@{}lccc@{}}
\toprule
\textbf{Matrix} & \shortstack{\textbf{Unitarity Dev.}\\\textbf{$\varepsilon_{U}(T)$}} & \shortstack{\textbf{Cond.\ Number}\\\textbf{$\kappa(T)$}} & \shortstack{\textbf{Norm.\ Port Power}\\\textbf{$P_{\mathrm{av}}(T)$}} \\ \midrule
$F$ (Standalone Passive Layer) & $0.14224$ & $1.22277$ & $0.1 \pm 0.0075$ \\
$T^{(1)}$ & $0.26620$ & $1.47736$ & $0.1 \pm 0.0096$ \\
$T^{(2)}$ & $0.24618$ & $1.46375$ & $0.1 \pm 0.0093$ \\
$T^{(3)}$ & $0.20318$ & $1.39327$ & $0.1 \pm 0.0061$ \\
$T^{(4)}$ & $0.24896$ & $1.41840$ & $0.1 \pm 0.0090$ \\
$T^{(5)}$ & $0.24507$ & $1.45646$ & $0.1 \pm 0.0064$ \\
$T^{(6)}$ & $0.23626$ & $1.46099$ & $0.1 \pm 0.0099$ \\ \bottomrule
\end{tabular}
\end{table}

\section{Monte Carlo Robustness Simulation}
\label{sec:S2}
In practical settings, signal reconstruction accuracy depends on physical hardware limitations, including intensity measurement noise, phase-shifter quantization, and interconnect losses \cite{SI_markowitz2023auto}. To model the dominant hardware imperfections arising within the cascaded microwave circuit layers and at the power detectors, we implemented a multistep numerical Monte Carlo robustness analysis across $1,000$ random trials for projection counts $K \in \{5, 6, 7, 8\}$ using Python's \texttt{JAX}/\texttt{SciPy} and \texttt{CVXPY} that simultaneously perturbs the sensing matrices $U^{(k)}$ and the measured output intensities $\bar{y}_{n}^{(k)}$. 
\begin{itemize}
    \item \textbf{Lossy sensing matrix noise:} Mode-dependent attenuation and hardware calibration imperfections are modeled by left-multiplying each sensing matrix $U^{(k)}$ with a random positive-definite loss filter $L_{\epsilon} = V D_{\epsilon} V^{\dagger}$, yielding the perturbed non-unitary sensing matrix $U_{\epsilon}^{(k)} = L_{\epsilon} U^{(k)}$. Here, $V \in U(N)$ is a Haar-random unitary matrix and $D_{\epsilon} = \operatorname{diag}(d_{1;\epsilon}, \dots, d_{N;\epsilon})$ is a diagonal attenuation matrix with entries $d_{i;\epsilon} = 1 - \epsilon d_{\mathrm{noise}}$, where $d_{\mathrm{noise}} \sim \mathcal{U}(0,1)$. We set $\epsilon = 0.174$, which produces an average relative matrix error $\|U^{(k)} - U_{\epsilon}^{(k)}\|_{2}^{2} / \|U^{(k)}\|_{2}^{2} = 1\%$ across the ensemble. Because $1 - \epsilon \le d_{i;\epsilon} \le 1$, the perturbation is strictly lossy ($\|L_{\epsilon}\|_{2} \le 1$) and attenuates wave energy across modes without introducing non-physical amplification.
    \item \textbf{Power detector noise:} The measured port intensities are corrupted directly by additive detector noise $\bar{y}_{n;\delta}^{(k)} = \bar{y}_{n}^{(k)} + \delta \bar{y}_{\mathrm{noise}}$, with $y_{\mathrm{noise}} \sim \mathcal{U}(0,1)$ and $\delta = 0.01$ ($1\%$ noise strength).
\end{itemize}

\begin{table}[htbp]
\caption{Layer-by-Layer Hardware Perturbation Monte Carlo Robustness Analysis ($N = 10$, $1,000$ Trials per Entry)}
\label{tab:monte_carlo}
\setlength{\tabcolsep}{4.5pt}
\begin{tabular}{@{}lcccc@{}}
\toprule
 & \multicolumn{4}{c}{\textbf{Batch Distance Median $d(\mathbf{x}, \tilde{\mathbf{x}})$}} \\ \cmidrule(l){2-5}
\textbf{Hardware Perturbation Scenario} & \textbf{$K = 5$} & \textbf{$K = 6$} & \textbf{$K = 7$} & \textbf{$K = 8$} \\ \midrule
Sensing matrix noise ($1\%$) & $5.24 \times 10^{-4}$ & $3.45 \times 10^{-4}$ & $2.55 \times 10^{-4}$ & $2.01 \times 10^{-4}$ \\
Power detector noise ($1\%$) & $7.28 \times 10^{-4}$ & $4.04 \times 10^{-4}$ & $2.67 \times 10^{-4}$ & $2.26 \times 10^{-4}$ \\
Sensing and detector noise combined & $1.17 \times 10^{-3}$ & $7.56 \times 10^{-4}$ & $5.53 \times 10^{-4}$ & $4.34 \times 10^{-4}$ \\ \bottomrule
\end{tabular}
\end{table}

As summarized in Table~\ref{tab:monte_carlo}, the median batch dissimilarity $d(\mathbf{x}, \tilde{\mathbf{x}})$ across $1,000$ random trials decreases monotonically as the number of projections $K$ increases from $5$ to $8$ across all perturbation scenarios, falling from $1.17 \times 10^{-3}$ at $K=5$ to $4.34 \times 10^{-4}$ at $K=8$ under combined $1\%$ lossy sensing matrix and $1\%$ detector noise.

\section{Backend processing pipeline and signal reconstruction}
\label{sec:S3}
To connect the hardware measurements to the digital PhaseLift reconstruction, we process the experimental data through a three-stage hardware and software workflow summarized in Fig.~\ref{fig:WF} of the main text and algorithmically in Algorithm~\ref{alg:phaselift_pipeline}.

\begin{algorithm}[t!]
\small
\caption{End-to-End Hardware Calibration, Data Normalization, and PhaseLift SDP Reconstruction}
\label{alg:phaselift_pipeline}
\begin{algorithmic}[1]
\State \textbf{Inputs:} 6-bit phase sets $\{\Phi^{(k)}\}_{k=1}^{K}$; VNA matrices $U^{(k)}=[\mathbf{u}_{1}^{(k)},\ldots,\mathbf{u}_{N}^{(k)}] \in \mathbb{C}^{N \times N}$ wih $\mathbf{u}_{n}^{(k)}\in\mathbb{C}^{N\times 1}$ ($f_0 = 2.0\text{ GHz}$); measured powers $P_{\mathrm{dBm},n}^{(k)}$ ($N = 10$ ports); regularization parameter $\lambda = 10^{-3}$; ground-truth signal $x \in \mathbb{C}^{10}$. %
\vspace{2pt}
\State \textbf{Stage 0: Pre-Characterization (One-Time Static Hardware Calibration)} %
\State \textit{0.1--0.2 Hardware Setup:} Store 6-bit $\{\Phi^{(k)}\}_{k=1}^{K}$ in memory; measure $U^{(k)}$ via VNA and disconnect VNA. %
\For{$k = 1$ \textbf{to} $K$} \Comment{\textit{0.3 Build Sensing Matrices}}
    \State $\hat{U}^{(k)}=[\hat{\mathbf{u}}_{1}^{(k)},\ldots,\hat{\mathbf{u}}_{N}^{(k)}]$, \quad with $ \hat{\mathbf{u}}_{n}^{(k)}\gets \mathbf{u}_{1}^{(k)}/\Vert \mathbf{u}_{n}^{(k)} \Vert  \quad \forall n\in\{1,\ldots,N\}$
    \State Extract rows $[\hat{\mathbf{u}}_n^{(k)}]^\dagger$ of $\hat{U}^{(k)}$ and compute $A_n^{(k)} \gets \hat{\mathbf{u}}_n^{(k)} [\hat{\mathbf{u}}_n^{(k)}]^\dagger, \quad \forall n \in \{1, \dots, N\}$
\EndFor
\vspace{2pt}
\State \textbf{Stage 1: Local-Oscillator-Free Unitary Mixing (Power Signal Gathering)}
\State \textit{1.1--1.2 Signal Mixing:} Inject $x \in \mathbb{C}^{10}$ (Setup I--III); sequentially apply $\{\Phi^{(k)}\}_{k=1}^{K}$ via STM32.
\For{$k = 1$ \textbf{to} $K$} \Comment{\textit{1.3 Intensity Detection \& Power Normalization}}
    \State $P_n^{(k)} \gets 10^{P_{\mathrm{dBm},n}^{(k)} / 10}, \quad \forall n \in \{1, \dots, N\}$ \Comment{Convert dBm to linear power (mW)}
    \State $\bar{y}_n^{(k)} \gets P_n^{(k)} \big/ \sum_{m=1}^{N} P_m^{(k)}, \quad \forall n \in \{1, \dots, N\}$ \Comment{Per-projection total power normalization}
\EndFor
\vspace{2pt}
\State \textbf{Stage 2: Digital Postprocessing (PhaseLift Convex SDP Reconstruction)}
\State \textit{2.1 Problem Lifting:} Lift $\tilde{x} \in \mathbb{C}^{10}$ to $\tilde{X} = \tilde{x}\tilde{x}^\dagger \succeq 0$ with $|\langle \hat{u}_n^{(k)}, \tilde{x} \rangle|^2 \equiv \operatorname{Tr}(A_n^{(k)} \tilde{X}) = \bar{y}_n^{(k)}$.
\State \textit{2.2 Convex SDP Solver (\texttt{CVXPY} with \texttt{SCS}/\texttt{MOSEK}):}
\State $\tilde{X}^* \gets \arg\min_{\tilde{X} \succeq 0,\, \tilde{X} \in \mathbb{C}^{10\times10}} \left[ \frac{1}{2} \sum_{n=1}^{N} \sum_{k=1}^{K} \big(\operatorname{Tr}(A_n^{(k)} \tilde{X}) - \bar{y}_n^{(k)}\big)^2 + \lambda \operatorname{Tr}(\tilde{X}) \right]$
\State \textit{2.3 Spectral Rank-1 Extraction:} Eigendecompose $\tilde{X}^* = \sum_{i=1}^{N} \sigma_i v_i v_i^\dagger$ ($\sigma_1 \ge \sigma_2 \ge \dots \ge \sigma_N \ge 0$).
\State $\tilde{x} \gets v_1 / \|v_1\|_2$ \Comment{Recovers $\tilde{x}$ modulo $\mathrm{U}(1)$}
\State \textit{2.4 Global $\mathrm{U}(1)$ Phase Alignment:} $\tilde{x}_{\mathrm{aligned}} \gets \exp\!\big(-i \arg(\langle x, \tilde{x} \rangle)\big)\, \tilde{x}$
\State \textbf{Output:} Reconstructed signal $\tilde{x}$ (and phase-aligned vector $\tilde{x}_{\mathrm{aligned}}$).
\end{algorithmic}
\end{algorithm}

In \textbf{Stage 0 (Pre-Characterization and One-Time Static Hardware Calibration)}, $K$ random phase configurations $\{\Phi^{(k)}\}_{k=1}^{K}$ are discretized to 6-bit resolution and stored in non-volatile memory. A vector network analyzer (VNA) measures the $N \times N$ ($N=10$) complex forward scattering matrices $U^{(k)}$ at $f_0 = 2.0\text{ GHz}$ for each configuration $k \in \{1, \dots, K\}$ before being disconnected from the setup.
To compensate for overall insertion loss and standardize the sensing operators, each measured scattering matrix is normalized by its Frobenius norm, $\hat{U}^{(k)} = U^{(k)} / \|U^{(k)}\|_F$, from which the $n$-th row $[\hat{u}_n^{(k)}]^\dagger$ is extracted to pre-compute the calibrated rank-1 positive semidefinite sensing matrices $A_n^{(k)} = \hat{u}_n^{(k)} [\hat{u}_n^{(k)}]^\dagger$.

In \textbf{Stage 1 (LO-Free Unitary Mixing and Power Signal Gathering)}, an unknown complex input vector $x \in \mathbb{C}^{10}$ (prepared via Setup I, II, or III) is injected into the programmable RF mixer while an STM32 microcontroller sequentially applies the $K$ pre-stored 6-bit phase states.
At each projection $k$, a multi-channel power meter records the time-averaged logarithmic power levels $P_{\mathrm{dBm}, n}^{(k)}$ across the $N=10$ output ports.
Rather than normalizing by the peak channel reading, the raw logarithmic values are converted to linear power in milliwatts, $P_n^{(k)} = 10^{P_{\mathrm{dBm}, n}^{(k)} / 10}$, and normalized by the total output power captured during the $k$-th projection, $\bar{y}_n^{(k)} = P_n^{(k)} / \sum_{m=1}^{N} P_m^{(k)}$, to ensure energy consistency with the Frobenius-normalized sensing operators and stabilize the numerical solver.

In \textbf{Stage 2 (Digital Postprocessing and PhaseLift Convex SDP Reconstruction)}, the quadratic intensity measurements $|\langle \hat{u}_n^{(k)}, \tilde{x} \rangle|^2 = \bar{y}_n^{(k)}$ are lifted to linear trace constraints $\operatorname{Tr}(A_n^{(k)}\tilde{X}) = \bar{y}_n^{(k)}$ over the Hermitian positive semidefinite cone $\tilde{X} = \tilde{x}\tilde{x}^\dagger \succeq 0$.
The PhaseLift recovery is formulated as the regularized least-squares trace-minimization semidefinite program (SDP)~\cite{SI_candes2013phaselift, SI_becker2011templates}:
\begin{equation}
J(\tilde{X}) = \frac{1}{2} \sum_{n=1}^{N} \sum_{k=1}^{K} \left( \operatorname{Tr}\!\left(A_n^{(k)}\tilde{X}\right) - \bar{y}_n^{(k)} \right)^2 + \lambda \operatorname{Tr}(\tilde{X}), \quad \text{s.t. } \tilde{X} \succeq 0.
\label{eq:SDP_formulation}
\end{equation}
Because the per-projection power normalization enforces $\sum_{n=1}^{N} \bar{y}_n^{(k)} = 1 \approx \operatorname{Tr}(\tilde{X})$, the $\lambda$-scaled trace norm in Eq.~\eqref{eq:SDP_formulation} acts primarily as a convex regularizer against experimental noise and 6-bit phase quantization perturbations rather than the sole driver of rank deficiency. The uniqueness of the rank-1 solution stems from the geometric intersection of the $K \times N$ measurement hyperplanes with the positive semidefinite cone $\tilde{X} \succeq 0$~\cite{SI_gross2015partial}. Parameter sweeps over $\lambda \in [10^{-5}, 1]$ in post-processing established $\lambda = 10^{-3}$ as the optimal regularization parameter across all reconstructions.

We implement Eq.~\eqref{eq:SDP_formulation} in Python using the \texttt{CVXPY} modeling language~\cite{SI_diamond2016cvxpy, SI_agrawal2018rewriting} and solve the resulting conic program via the operator-splitting solver \texttt{SCS}~\cite{SI_odonoghue2016conic} (or interior-point solvers such as \texttt{MOSEK}~\cite{SI_nemirovski2008interior, SI_roos2005interior}) to obtain the globally optimal matrix $\tilde{X}^*$.
Finally, spectral rank-1 projection is performed via the eigendecomposition $\tilde{X}^* = \sum_{i=1}^{N} \sigma_i v_i v_i^\dagger$ ($\sigma_1 \ge \sigma_2 \ge \dots \ge \sigma_N \ge 0$), extracting the reconstructed complex vector from the principal eigenvector as $\tilde{x} = v_1 / \|v_1\|_2$ uniquely modulo a global $\mathrm{U}(1)$ phase factor, which is aligned against the ground-truth signal $x$ via inner-product phase factoring.
To ensure reproducibility, we provide the raw calibrated S-matrices for the $K$ projections and the accompanying Python reconstruction scripts in the Supplementary Information.

To determine the optimal regularization weight $\lambda$ in Eq.~\eqref{eq:SDP_formulation}, we evaluated the trade-off between measurement data fidelity and trace-norm regularization. Because $\lambda$ is a purely computational hyperparameter applied during Stage~2, its tuning is completely decoupled from the physical hardware calibration and power acquisition in Stages~0 and~1; consequently, parameter optimization can be performed entirely in digital post-processing without increasing the experimental burden. Using a benchmark input configuration ($n=5$), we swept $\lambda$ across the interval $[10^{-5}, 1]$ and monitored the reconstruction figure of merit (FOM), specifically tracking how the norm and phase of the recovered vector vary with $\lambda$ (as shown in Fig.~\ref{fig:F3}\textbf{c} of the main text). When $\lambda$ is excessively large, the trace penalty dominates the least-squares residual and artificially biases the eigenvalues of $\tilde{X}^*$ toward zero; conversely, an overly small $\lambda$ under-suppresses noise-induced sub-leading eigenvalues arising from 6-bit phase quantization and power-meter fluctuations. We found that $\lambda = 10^{-3}$ provides an optimal balance and yields robust reconstructions, and we fixed this value across all subsequent input signals.

\section{Algorithm Benchmarking}
\label{sec:S4}
To contextualize the performance of our hardware-embedded convex SDP approach, we benchmarked PhaseLift (\texttt{CVXPY}/\texttt{SCS}, $\lambda = 10^{-3}$) directly against non-convex Wirtinger Flow~\cite{SI_candes2015phase, SI_yonel2019generalization} operating on the exact same pre-characterized 10-port sensing matrices and experimental intensity measurements $\bar{y}_{n}^{(k)} = |\langle \hat{u}_{n}^{(k)}, \mathbf{x} \rangle|^{2}$ from Setup~III (Sparse Signal~1 and Sparse Signal~2, $K \in \{1, \dots, 9\}$).

Although Wirtinger Flow operates directly on $\mathbf{x} \in \mathbb{C}^{N}$ with $\mathcal{O}(N)$ memory complexity, compared to the $\mathcal{O}(N^{2})$ lifted matrix variable $\tilde{X} \in \mathbb{C}^{N \times N}$ of PhaseLift~\cite{SI_candes2013phaselift}, and achieves a 4.2$\times$--6.8$\times$ runtime speedup across $K \in \{5, \dots, 9\}$ ($66\text{--}90\text{ ms}$ vs.\ $308\text{--}521\text{ ms}$ on the same host, excluding a single $901\text{ ms}$ solver spike at $K=6$ in Signal~1), its convergence at low projection counts ($K \le 4$) is sensitive to initialization. Specifically, at $K = 4$, randomly initialized Wirtinger Flow stagnates in spurious local minima with large $\mathrm{U}(1)$ dissimilarity relative to PhaseLift ($d = 2.25 \times 10^{-1}$ for Signal~1 and $2.84 \times 10^{-1}$ for Signal~2), whereas spectral initialization reduces this discrepancy to $8.05 \times 10^{-3}$ and $1.23 \times 10^{-2}$, respectively. Once $K \ge 5$ projections are acquired, both spectral and random Wirtinger Flow converge to the same solution as convex PhaseLift, reaching tight $\mathrm{U}(1)$ agreement at $K = 9$ ($d = 1.63 \times 10^{-4}$ for Signal~1 and $2.59 \times 10^{-4}$ for Signal~2) with comparable relative intensity fit residuals $\|\,|\hat{U}\tilde{\mathbf{x}}|^{2} - \bar{\mathbf{y}}\,\|_{2} / \|\bar{\mathbf{y}}\|_{2}$ of $0.072\text{--}0.073$ (Wirtinger Flow) vs.\ $0.078\text{--}0.079$ (PhaseLift). By mapping to a convex formulation, PhaseLift eliminates initialization sensitivity entirely, while the same analog hardware front-end remains fully compatible with faster $\mathcal{O}(N)$-memory Wirtinger Flow decoding once $K \ge 5\text{--}6$. Table~\ref{tab:benchmark} summarizes these experimental benchmarking metrics.

\begin{table}[htbp]
\caption{Experimental Benchmarking: PhaseLift SDP vs.\ Wirtinger Flow on Setup~III Sensing Matrices ($N=10$, Sparse Signals~1 and~2)}
\label{tab:benchmark}
\scriptsize
\setlength{\tabcolsep}{2pt}
\renewcommand{\arraystretch}{1.25}
\begin{tabular}{@{}lccccc@{}}
\toprule
\textbf{Algorithm} & \textbf{Mem.} & \shortstack{\textbf{Init.}\\\textbf{Sens.}} & \shortstack{\textbf{Runtime [ms]}\\\textbf{($K=5/9$)}} & \shortstack{\textbf{Rel.\ Res.}\\\textbf{(S1 / S2)}} & \shortstack{\textbf{$d(\tilde{\mathbf{x}}_{\mathrm{PL}}, \tilde{\mathbf{x}}_{\mathrm{WF}})$}\\\textbf{($K=4 \to 9$)}} \\ \midrule
\shortstack[l]{PhaseLift\\(\texttt{CVXPY}/\texttt{SCS})} & $\mathcal{O}(N^{2})$ & \shortstack{None\\(Global)} & \shortstack{S1: $308.5/500.2$\\S2: $322.6/521.1$} & \shortstack{$0.0778$\\$0.0793$} & Reference \\ \addlinespace[4pt]
\shortstack[l]{Wirtinger Flow\\(Spectral Init.)} & $\mathcal{O}(N)$ & \shortstack{Low\\($K \ge 5$)} & \shortstack{S1: $66.0/89.8$\\S2: $76.1/81.5$} & \shortstack{$0.0722$\\$0.0732$} & \shortstack{S1: $8.05{\times}10^{-3} \to 1.63{\times}10^{-4}$\\S2: $1.23{\times}10^{-2} \to 2.59{\times}10^{-4}$} \\ \addlinespace[4pt]
\shortstack[l]{Wirtinger Flow\\(Random Init.)} & $\mathcal{O}(N)$ & \shortstack{High\\($K \le 4$)} & \shortstack{S1: $66.0\text{--}89.8^{*}$\\S2: $76.1\text{--}81.5^{*}$} & \shortstack{$0.0722$\\$0.0732$} & \shortstack{S1: $2.25{\times}10^{-1} \to 1.63{\times}10^{-4}$\\S2: $2.84{\times}10^{-1} \to 2.59{\times}10^{-4}$} \\ \bottomrule
\end{tabular}
\end{table}

%%=============================================================%%
%% Supplementary References
%%=============================================================%%

\end{document}